\PassOptionsToPackage{hypertexnames=false}{hyperref}
\documentclass[twocolumn]{aastex7}

\let\tablenum\relax
\usepackage{hyperref}

\usepackage[separate-uncertainty,multi-part-units = single,group-digits=false]{siunitx}
\usepackage{bm}

\usepackage{natbib}

\usepackage{chemformula}
\usepackage{amsmath}
\usepackage{multirow}

\shorttitle{Confirming STORM~58 ONC Membership}
\shortauthors{Franson et al.}

\begin{document}

\title{Storms are Brewing in Orion:\\Nineteen Years of Imaging Confirms ONC Membership for the Candidate Exomoon Host STORM~58}

\author[0000-0003-4557-414X]{Kyle Franson}
\altaffiliation{NHFP Sagan Fellow}
\affiliation{Department of Astronomy \& Astrophysics, University of California, Santa Cruz, Santa Cruz, CA 95064, USA}
\affiliation{Department of Astronomy, University of Michigan, Ann Arbor, MI 48109, USA}
\email{kfranson@ucsc.edu}

\author[0000-0002-9521-9798]{Mary Anne Limbach}
\affiliation{Department of Astronomy, University of Michigan, Ann Arbor, MI 48109, USA}
\email{mlimbach@umich.edu}

\author[0000-0001-7246-5438]{Andrew Vanderburg}
\affiliation{Center for Astrophysics | Harvard \& Smithsonian, 60 Garden Street, Cambridge, MA 02138, USA}
\email{avanderburg@cfa.harvard.edu}

\author[0000-0003-1863-4960]{Matthew De Furio}
\affiliation{Department of Astronomy, The University of Texas at Austin, Austin, TX 78712, USA}
\email{defurio@utexas.edu}

\author[0000-0001-9811-568X]{Adam Kraus}
\affiliation{Department of Astronomy, The University of Texas at Austin, Austin, TX 78712, USA}
\email{alk@astro.as.utexas.edu}

\author[0000-0001-8943-9148]{Reza Ashtari}
\affiliation{Johns Hopkins University Applied Physics Laboratory, 11100 Johns Hopkins Road, Laurel, MD 20723, USA}
\email{reza.ashtari@jhuapl.edu}

\author[0009-0004-7835-3356]{Matson Garza}
\affiliation{Department of Astronomy, Harvard University, 60 Garden Street, Cambridge, MA 02138, USA}
\affiliation{Center for Astrophysics | Harvard \& Smithsonian, 60 Garden Street, Cambridge, MA 02138, USA}
\email{mgarza@fas.harvard.edu}

\author[0009-0008-5864-9415]{Brooke Kotten}
\altaffiliation{NSF Graduate Research Fellow}
\affiliation{Department of Astronomy, University of Michigan, Ann Arbor, MI 48109, USA}
\email{bkotten@umich.edu}

\author[0000-0003-3654-1602]{Andrew W. Mann}
\affiliation{Department of Physics and Astronomy, University of North Carolina at Chapel Hill, Chapel Hill, NC 27599-3255, USA}
\email{awmann@unc.edu}

\author[0000-0003-2015-5029]{Allison M. McCarthy}
\affiliation{School of Physics, Trinity College Dublin, The University of Dublin, Dublin 2, D02 PN40, Ireland}
\email{mccara45@tcd.ie}

\author[0000-0001-6098-3924]{Andrew Skemer}
\affiliation{Department of Astronomy \& Astrophysics, University of California, Santa Cruz, Santa Cruz, CA 95064, USA}
\email{askemer@ucsc.edu}

\author[0000-0003-0489-1528]{Johanna M. Vos}
\affiliation{School of Physics, Trinity College Dublin, The University of Dublin, Dublin 2, D02 PN40, Ireland}
\email{johanna.vos@tcd.ie}

\begin{abstract}
STORM~58 is a candidate planetary-mass member of the Orion Nebula Cluster (ONC) with a JWST/NIRCam light curve that exhibits multiple dimming events consistent with transiting satellites. This interpretation depends on STORM~58 being a young ONC member rather than a foreground field brown dwarf or a background source. Here, we measure the proper motion of STORM~58 over an $18.8 \, \mathrm{yr}$ baseline by combining archival 2003 Keck/NIRC2 $K^\prime$ imaging with 2022 JWST/NIRCam imaging. This yields $(\mu_E,\mu_N)=(1.8\pm0.4,\,2.2\pm0.3)\,\mathrm{mas\,yr^{-1}}$, within ${\approx}1.5\sigma$ of the kinematics of other ONC sources in the field. Comparisons against three empirical foreground populations yield Bayes factors of $155$--$580$ in favor of ONC membership, corresponding to a membership probability of ${>}99.9\%$ for a conservative prior on field contamination. We rule out a background source by comparing the extinction toward STORM~58 with that expected through OMC-1. The shape of its spectral energy distribution limits the extinction to $A_V < 12.5 \, \mathrm{mag}$, whereas submillimeter dust maps imply $A_V \approx 66$--$107 \, \mathrm{mag}$ through OMC-1 at the position of STORM~58. Together, the proper-motion and extinction constraints establish STORM~58 as a young, planetary-mass member of the ONC and support the interpretation of its dimming events as candidate satellite transits.
\end{abstract}


\section{Introduction}

As the nearest site of ongoing massive-star formation, the Orion Nebula Cluster (ONC) has long served as a laboratory for studying young stellar and substellar populations in a dense environment \citep[e.g.,][]{odellOrionNebulaIts_2001,muenchStarFormationOrion_2008}. Advances in angular resolution, sensitivity, and wavelength coverage have extended the membership census of the ONC to progressively lower masses \citep[e.g.,][]{hillenbrandStellarPopulationStarforming_1997,robbertoHubbleSpaceTelescope_2013,drassBimodalInitialMass_2016,defurioBinaryFormationOrion_2022}, with JWST now reaching Jovian-mass sensitivity \citep[e.g.,][]{mccaughreanJwstSurveyTrapezium_2023,luhmanCandidatesSubstellarMembers_2024}. At these masses, establishing cluster membership is essential for interpreting each object's mass, radius, and evolutionary state.

Foreground field ultracool dwarfs and background sources are the primary contaminants among candidate planetary-mass ONC members. Multi-band photometry can identify sources with colors consistent with young, cool objects but can leave their membership ambiguous \citep[e.g.,][]{lucasDeepSurveyBrown_2005,caballeroContaminationFieldLatem_2008,weightsInfraredSpectroscopyAnalysis_2009,luhmanCandidatesSubstellarMembers_2024}. Spectroscopy can provide direct evidence of youth \citep[e.g.,][]{hillenbrandStellarPopulationStarforming_1997,lucasSpectroscopyPlanetaryMass_2006,weightsInfraredSpectroscopyAnalysis_2009,luhmanJwstSpectraBrown_2025}, but sufficiently constraining spectra are not always available for the faintest sources. For such objects, long-term proper-motion measurements can provide an independent membership test through comparison with the kinematics expected for ONC members \citep[e.g.,][]{jonesProperMotionsVariabilities_1988,darioStructureDynamicsStar_2014,darioInsyncStellarKinematics_2017,kimStellarProperMotions_2019,theissen3dKinematicsOrion_2022,wei3dKinematicsOrion_2024}. Background sources, particularly toward the Trapezium cluster, can instead be ruled out by comparing a source's best-fit extinction with that expected through the background molecular cloud OMC-1 \citep{scandariatoExtinctionMapOmc1_2011,schullerProbingStructureMassive_2021,defurioIdentificationTurnoverInitial_2025}. Together, these tests can establish ONC membership for low-mass sources that lack spectroscopy.

STORM~58 is a candidate planetary-mass (${\sim}8.5 \, M_\mathrm{Jup}$; \citealt{limbachStormsAreBrewing_2026}) object projected near the center of the Trapezium cluster. First identified as the substellar candidate ONC J083.81688--005.39186 by \citet{luhmanCandidatesSubstellarMembers_2024}, STORM~58 was subsequently imaged in a 36-hour JWST/NIRCam time-domain survey of the ONC \citep[JWST GO~8155;][]{limbachStormsAreBrewing_2026}. These observations have revealed four short-duration ($1{-}3 \, \mathrm{hour}$) dimming events consistent with three transiting companions \citep{ashtariStormsAreBrewing_2026,vanderburgStormsAreBrewing_2026}. If STORM~58 is a young ONC member, these signals are consistent with transits by ${\approx}5{-}10 \, R_\oplus$ satellites (inferred masses of $0.5{-}10 \, M_\oplus$) on ${\sim}1{-}5 \, \mathrm{day}$ orbits. If confirmed, these transits would provide a benchmark for studying newly formed satellites outside the Solar System \citep{vanderburgStormsAreBrewing_2026}.

However, the inferred sizes and nature of the candidate transiting bodies depend on the host's membership. An older foreground brown dwarf would imply smaller companions around a more massive substellar host, while a background source would leave the host distance and radius uncertain. Confirming the ONC membership of STORM~58 is thus critical to establish it as a candidate exomoon system.

Here, we assess the ONC membership of STORM~58 against both the foreground and background scenarios. To test whether it is a foreground interloper, we recover STORM~58 in archival 2003 Keck/NIRC2 imaging and combine these data with 2022 JWST/NIRCam imaging to measure its proper motion over an $18.8 \, \mathrm{yr}$ baseline. To test whether it is a background source, we compare the extinction inferred from its spectral energy distribution (SED) with that expected through OMC-1. Section \ref{sec:observations} describes the NIRC2 and NIRCam datasets, and Section \ref{sec:methods} presents our astrometric measurements of STORM~58 and comparison sources in the field. Section \ref{sec:results} presents the proper-motion and extinction analyses. We summarize our conclusions in Section \ref{sec:summary}.

\section{Observations\label{sec:observations}}
\subsection{Keck/NIRC2 Adaptive Optics Imaging}
We reduce archival $K^{\prime}$ ($\lambda_c = 2.124 \, \mathrm{\mu m}$, $\Delta\lambda = 0.351 \, \mathrm{\mu m}$) imaging of the ONC taken with the NIRC2 camera on the Keck II telescope at Keck Observatory on UT 2003 December 8 (PI J. Patience).\footnote{There are additional archival datasets in which STORM~58 appears in one or more frames, including Keck/NIRC2 narrow-camera $K^{\prime}$-band data from UT 2006 December 6 (PI J. Patience), Keck/NIRC2 narrow-camera $\mathrm{Br}\gamma$-band imaging from UT 2008 January 21 (engineering time), and Gemini-N/NIRI \citep{hodappGeminiNearinfraredImager_2003} multi-band ($\mathrm{H}_2$, [\ion{Fe}{2}], and $K$) imaging from UT 2008 November 15 and UT 2009 December 10 (PI J. Bally). Here, we focus on the 2003 NIRC2 data because of their longer time baseline.} These data were obtained in field-tracking mode with natural guide star adaptive optics \citep{wizinowichAstronomicalScienceAdaptive_2013}, guiding on $\theta^1$~Ori~A, and the wide camera, which has a plate scale of ${\approx}40 \, \mathrm{mas} \, \mathrm{px^{-1}}$.\footnote{We carry out an independent fit of the wide-camera plate scale and north-alignment angle in Section~\ref{sec:nirc2_plates}.} STORM~58 appears in a total of two frames: one with a single $10\, \mathrm{s}$ coadd and one with three $10 \, \mathrm{s}$ coadds. It is detected at an S/N of ${\approx}25$ in each frame with an average FWHM of $94 \times 74 \, \mathrm{mas}$ along the major and minor axes of the PSF. The PSF is modestly elongated toward the AO guide star, likely due to anisoplanatism. These frames were read out across the full $1024 \times 1024$-pixel detector for a $40\farcs96 \times 40\farcs96$ field of view.

\subsection{JWST/NIRCam Imaging}
We combine the NIRC2 data with archival JWST/NIRCam F212N imaging of the ONC from GTO~1256 (PI M. McCaughrean; \citealt{mccaughreanJwstSurveyTrapezium_2023}). F212N ($\lambda_c = 2.122 \, \mathrm{\mu m}$, $\Delta\lambda = 0.025 \, \mathrm{\mu m}$) closely matches the central wavelength of the NIRC2 $K^\prime$ data, which avoids color-dependent shifts in binary systems and reduces photocenter differences from disk emission. Its narrow bandpass also keeps STORM~58 and many comparison sources unsaturated. For the saturated Trapezium stars, we instead measure positions from their diffraction spikes (Appendix~\ref{app:spike}).

GTO~1256 mapped a $10\farcm9\times7\farcm5$ region spanning the inner ONC and Trapezium cluster in 12 NIRCam filters. The F212N observations were obtained as a mosaic, with each tile observed in full-frame mode (0\farcs031 per pixel in the short-wavelength channel) using the \texttt{SHALLOW2} readout pattern and six primary \texttt{INTRAMODULEX} dither positions without subpixel dithering. The dithering fills the gaps between the short-wavelength detectors and enables correction of bad pixels and cosmic rays. The total integration time per tile was ${\approx}773 \, \mathrm{s}$ \citep{mccaughreanJwstSurveyTrapezium_2023}.

The F212N mosaic was obtained between UT 2022 September 27 and October 1. We analyze only the region around the Trapezium stars that overlaps the NIRC2 field of view containing STORM~58. Four F212N exposures, all obtained on UT 2022 October 1, contain nearly all of this field: two place it on the NRCB4 detector and two on the NRCA3 detector. We measure astrometry on these individual calibrated exposures (Section~\ref{sec:nircam_astrometry}).

\section{Methods \label{sec:methods}}

\begin{figure*}
\includegraphics[width=\textwidth]{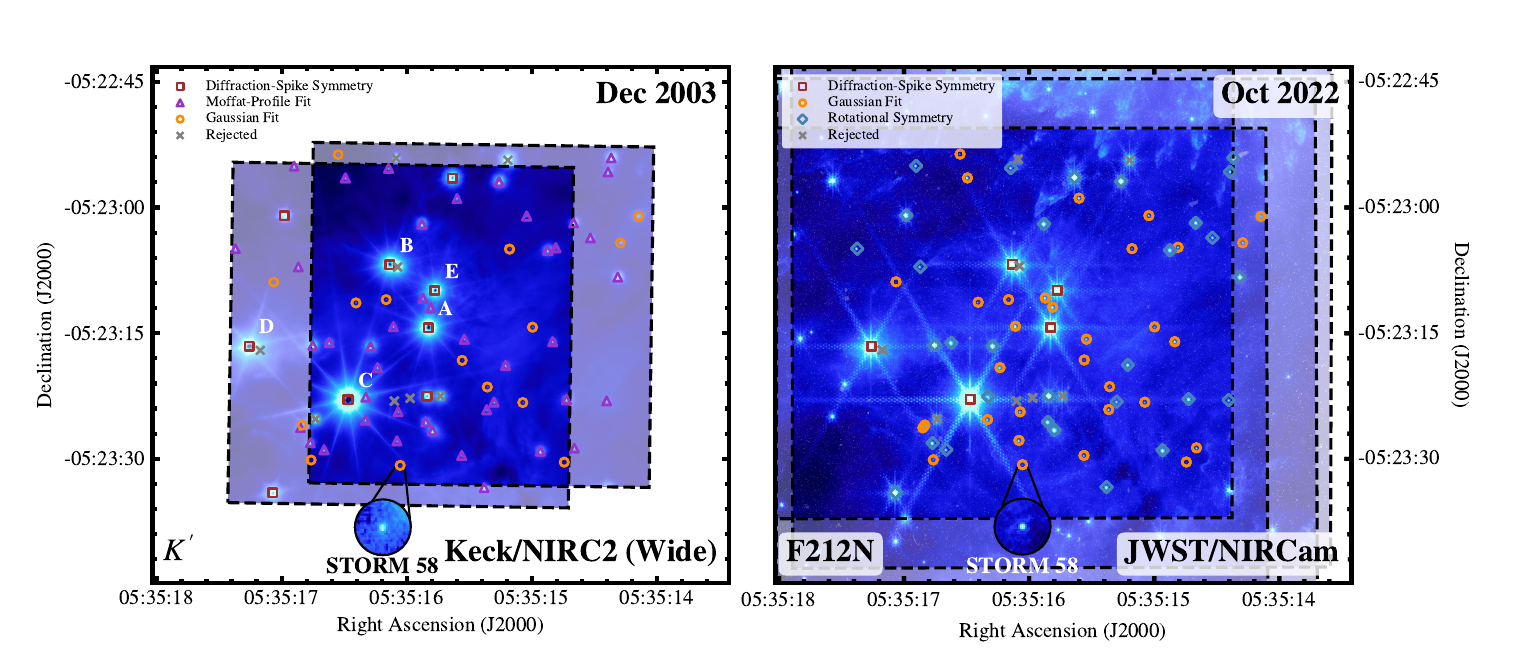}
\caption{Keck/NIRC2 $K^\prime$ wide-camera (left) and JWST/NIRCam F212N (right) imaging of the ONC and STORM~58. Each frame is displayed individually, with a $1^{\prime\prime}$-wide cutout around STORM~58 in which the exposures are registered on the fit position of STORM~58 before averaging. Markers denote the astrometric method used for each source in each instrument (Table~\ref{tab:source_classes}). Gray crosses mark six sources with no acceptable NIRC2 fit that are excluded from our analysis and, in the NIRCam panel, the two sources that we leave out of the NIRCam analysis (Section~\ref{sec:nircam_astrometry}).}
\label{fig:imaging}
\end{figure*}

\subsection{Overview and Source Classes \label{sec:overview}}

We measure the proper motion of each source from its positions in the 2003 NIRC2 and 2022 NIRCam imaging. At each epoch, all sources are measured in each individual frame, and their pixel positions are converted to eastward and northward offsets from a fixed origin in the Gaia DR3 reference frame \citep{gaiacollaborationGaiaDataRelease_2023}. For NIRC2, we fit a plate solution to HST reference sources and place it on the Gaia DR3 zero point (Section~\ref{sec:nirc2_plates}). The NIRCam positions are converted with the pipeline world coordinate system (WCS) of each frame, registered across the four frames, and tied to Gaia DR3 with a translation (Section~\ref{sec:nircam_registration}). Section~\ref{sec:proper_motions} combines the two epochs, and Section~\ref{sec:validation} validates each step. Unsaturated sources are fit with elliptical Gaussians, and saturated source positions are measured from their PSF wings or diffraction spikes (Table~\ref{tab:source_classes}). We compare the proper motion of STORM~58 with those of the 57 other unsaturated and saturated NIRC2 sources that have NIRCam astrometry, hereafter the comparison sources (Section~\ref{sec:proper_motions}).

\begin{deluxetable*}{lccl}
\tablecaption{Astrometric Source Classes \label{tab:source_classes}}
\tablecolumns{4}
\tablewidth{0pt}
\tablehead{
\colhead{Sources} & \colhead{Number} & \colhead{Precision (mas)} & \colhead{Astrometric Method}
}
\startdata
\multicolumn{4}{c}{Keck/NIRC2 (2003)} \\
\hline
Unsaturated & 15 & (8, 4) & Elliptical Gaussian fit \\
Saturated & 43 & (10, 7) & Elliptical Moffat fit \\
Diffraction-spike & 9 & (6, 9) & Diffraction-spike symmetry \\
\hline
\multicolumn{4}{c}{JWST/NIRCam (2022)} \\
\hline
Unsaturated & 32 & 1.8 & Elliptical Gaussian fit \\
Mildly saturated & 30 & 2.6 & Rotational symmetry of PSF wings \\
Diffraction-spike & 5 & 1.8 & Diffraction-spike symmetry \\
\enddata
\tablecomments{Only sources with proper motions (successful fits in both epochs) are included in this table. NIRC2 precisions are single-frame (east, north) values (Section~\ref{sec:nirc2_uncertainties}). NIRCam precisions are the median rms scatter among the four frames (Section~\ref{sec:nircam_registration}).}
\end{deluxetable*}

\subsection{Keck/NIRC2 Astrometry}

\subsubsection{Calibration and Source Selection}

Each frame is dark-subtracted and flat-fielded, and cosmic rays are identified and masked using \texttt{LA Cosmic} \citep{vandokkumCosmicrayRejectionLaplacian_2001}. The NIRC2 wide-camera distortion solution\footnote{\href{https://github.com/fuhaiastro/nirc2}{https://github.com/fuhaiastro/nirc2}} derived by H. Fu from 2011 observations of M92 \citep[see e.g.,][]{calanogLensModelsHerschelselected_2014} is applied using \texttt{rain},\footnote{\href{https://github.com/jsnguyen/rain}{https://github.com/jsnguyen/rain}} a Python implementation of the Drizzle algorithm \citep{fruchterDrizzleMethodLinear_2002}. All NIRC2 positions are measured on these distortion-corrected frames. Figure \ref{fig:imaging} shows these NIRC2 frames.

A total of 75 sources are identified in one or both frames. These sources fall into the three NIRC2 classes of Table~\ref{tab:source_classes}: unsaturated sources (15, including STORM~58), saturated sources with non-linear or saturated pixels but no clear diffraction spikes (49), and diffraction-spike sources with clear diffraction spikes (11, including $\theta^1$~Ori~A--E). We fit each source in each frame in which it appears and visually inspect the data, model, and residual images of all fits. Fourteen fits fail this inspection. Most rejected fits are of sources on the diffraction spikes or halos of bright stars in the field; we also reject $\theta^1$~Ori~B2/B3, an unresolved ${\approx}0\farcs12$ binary \citep{closeDiffractionlimitedVisibleLight_2013}, and two heavily saturated sources with too few unsaturated pixels to fit. Five of the affected sources have an acceptable fit in their other frame, which we use. The other six (four saturated sources and two diffraction-spike sources) have no acceptable fit, leaving 69 sources with NIRC2 astrometry (15 unsaturated, 45 saturated, and nine diffraction-spike sources). Of these, 43 are measured in both frames. We fit as many sources as possible to maximize the number available for comparison with the JWST astrometry.

\begin{figure*}
\includegraphics[width=\textwidth]{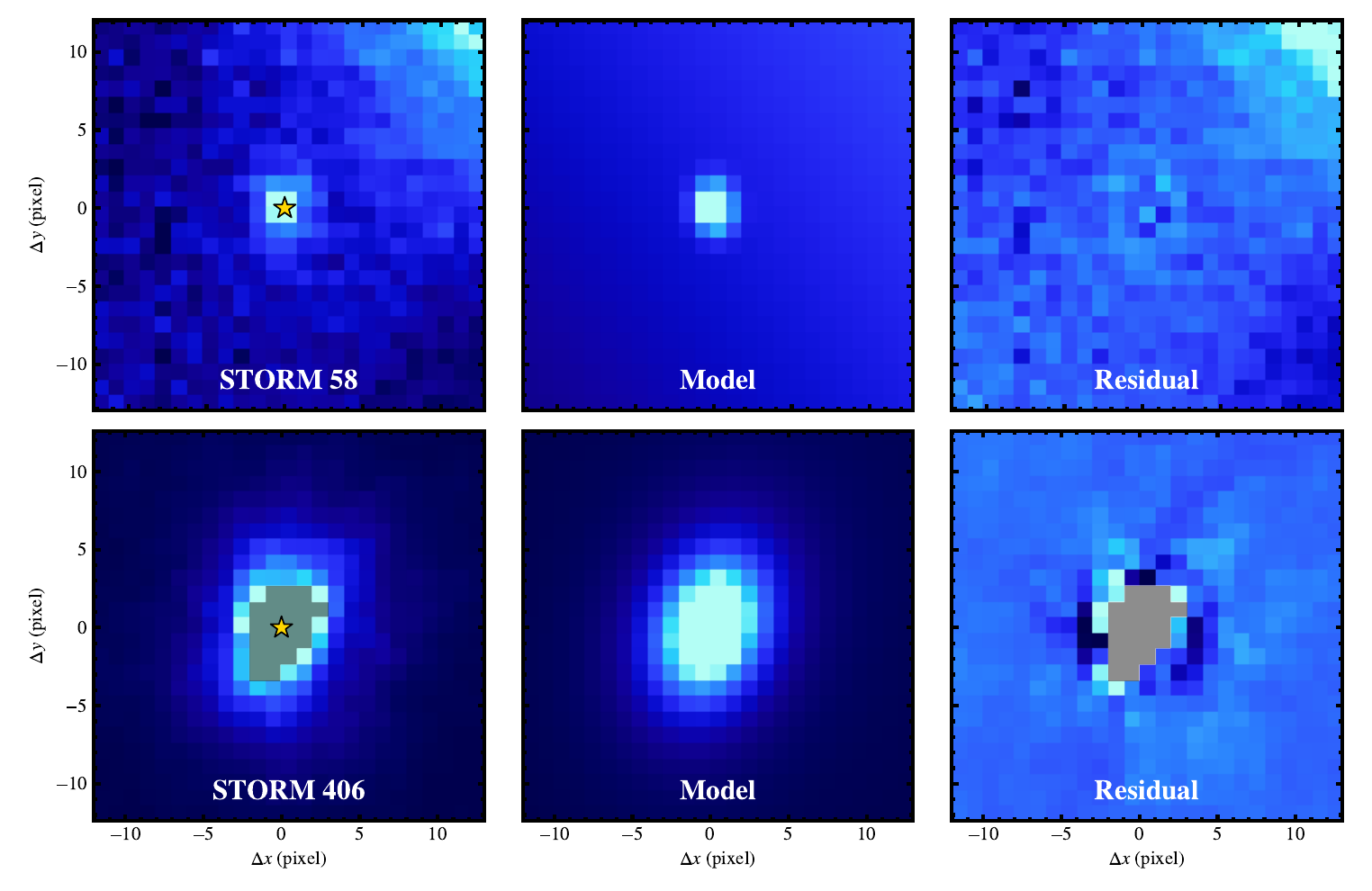}
\caption{Example NIRC2 fits for unsaturated and saturated sources. The stars in the data panels denote the fit position of each source. The top row shows the unsaturated source STORM~58, fit with an elliptical Gaussian, and the bottom row shows the saturated source STORM~406, fit with an elliptical Moffat profile. The columns show the data (left), model (middle), and residual (right). The data and model panels share a linear stretch, and each residual panel is scaled to the 99th percentile of its absolute residuals. Masked pixels are shown in gray and excluded from the fit. Note that the apparent elongation of STORM~406 is due to anisoplanatism; the source is unresolved in HST \citep{robbertoHubbleSpaceTelescope_2013} and JWST imaging.}
\label{fig:examples}
\end{figure*}

\subsubsection{Position Measurements \label{sec:nirc2_measurement}}

We fit the unsaturated and saturated sources with elliptical profiles (Figure~\ref{fig:examples}). This accounts for anisoplanatism, which causes sources to appear elongated radially toward the AO guide star, $\theta^1$~Ori~A, with typical axis ratios of ${\approx}0.7{-}0.8$ at separations ${\gtrsim}10^{\prime\prime}$ \citep[e.g.,][]{steinbringCharacterizingAdaptiveOptics_2002,cameronPrecisionAstrometryAdaptive_2009}. The same sources are round in the NIRCam F212N imaging.

For unsaturated sources, we first subtract a local background, taken as the median within an annulus 5--15 pixels from the source. The source is then fit with a two-dimensional elliptical Gaussian combined with a linearly varying background term across a $9\times9$-pixel cutout, with pixels from neighboring sources masked. The background term is needed to prevent the cluster's nebulosity from biasing the recovered centroids. STORM~58 itself lies on a smooth background, without filaments or knots in its fitting region (Figure~\ref{fig:examples}).

For saturated sources, we first mask any non-linear pixels ($\mathrm{DN} / \mathrm{coadd} > 10{,}000$ for NIRC2 data taken before UT 2023 November 20). Pixels enclosed by non-linear pixels are also masked, as heavily saturated pixels can read below this limit. Contaminating pixels from neighboring sources are also masked. The remaining pixels in a $25\times25$-pixel cutout are then fit with a two-dimensional elliptical Moffat profile combined with a linearly varying background term. We adopt a Moffat profile because of its heavier wings, which better represent the PSF when the central pixels are unavailable. For diffraction-spike sources, we instead measure positions from the symmetry between opposing diffraction spikes, which locates each source without using its saturated core. These sources are not among the comparison sources (Section~\ref{sec:proper_motions}), and Appendix~\ref{app:spike} describes this method.

\subsubsection{Plate Solution \label{sec:nirc2_plates}}

We convert each NIRC2 pixel position $(x_i, y_i)$ to the eastward and northward tangent-plane offsets 
\begin{align}
E_i \equiv \Delta \alpha_i \cos \delta_0,\qquad N_i \equiv \Delta \delta_i
\end{align}
of each source $i$ relative to a fixed origin at the Gaia DR3 J2016.0 position of $\theta^1$~Ori~C ($\alpha_0 = 05^{\mathrm h}35^{\mathrm m}16\fs47$, $\delta_0 = -05^\circ23'22\farcs91$; \citealt{gaiacollaborationGaiaDataRelease_2023}). 
We first correct source positions in each frame for achromatic differential atmospheric refraction (DAR) using Equation (12) of \citet{gublerDifferentialAtmosphericRefraction_1998}, with refraction constants from \texttt{PyERFA} \citep{kerkwijkLiberfaPyerfaV170_2020,tollerudLiberfaErfaV170_2019} and the humidity, temperature, and pressure recorded in the NIRC2 headers. At the airmass of these observations (1.1), the correction reaches $4.4 \, \mathrm{mas}$ across a $20^{\prime\prime}$ zenith separation. Following \citet{fransonDynamicalMassYoung_2023}, we estimate the chromatic DAR with Equation (11) of \citet{gublerDifferentialAtmosphericRefraction_1998} for limiting high- and low-temperature cases: $\theta^1$~Ori~C ($T_\mathrm{eff}=39000\pm1000 \, \mathrm{K}$; \citealt{simon-diazDetailedSpectroscopicAnalysis_2006}) with a TLUSTY OSTAR2002 model spectrum \citep{lanzGridNonlteLineblanketed_2003} and STORM~58 ($T_\mathrm{eff}=2251^{+102}_{-179} \, \mathrm{K}$; \citealt{vanderburgStormsAreBrewing_2026}) with a BT-Settl model spectrum \citep{allardModelsVerylowmassStars_2012,allardAtmospheresVeryLowmass_2012}. The resulting chromatic DAR of $0.7 \, \mathrm{mas}$ is well below the ${\approx}3 \, \mathrm{mas}$ static reference-frame uncertainty (Section~\ref{sec:nirc2_uncertainties}), so we do not correct for it.

We then apply a plate solution,
\begin{align}
E_i &= a x_i + b y_i + E_0 - c \, (x_i - 512 \, \mathrm{px})^2, \label{eq:plate_e}\\
N_i &= b x_i - a y_i + N_0, \label{eq:plate_n}
\end{align}
where $(E_0, N_0)$ is a translation fit separately for each frame and the $c$ term is an empirical east correction that is quadratic in the $x$ offset from the detector center. We include this correction because it lowers the cross-validated east residuals (see below). The coefficients $a = -s\cos\phi$ and $b = s\sin\phi$ encode the plate scale $s$ and the north-alignment angle $\theta_\mathrm{north}$, with $\phi = \mathtt{ROTPOSN} - \mathtt{INSTANGL} - \theta_\mathrm{north}$.
Here, \texttt{ROTPOSN} and \texttt{INSTANGL} are the header keywords for the rotator position and the NIRC2 instrumental position-angle zero point ($0.7^\circ$).

We fit these parameters to reference sources with their astrometry propagated to the NIRC2 epoch (2003.934). The Gaussian and Moffat positions give a plate scale $0.111 \pm 0.021\%$ smaller than the diffraction-spike positions do, so we fit a separate plate solution to each (hereafter the PSF-fit and diffraction-spike plates). Only the PSF-fit plate affects the position of STORM~58. The diffraction-spike plate is detailed in Appendix~\ref{app:spike}.

We anchor the PSF-fit plate to the proper-motion catalog of \citet[][hereafter the HST catalog]{kimStellarProperMotions_2019}, which combines HST imaging of the ONC from 1995 to 2015 with Keck/NIRC2 imaging of the BN/KL region from 2010 and 2014. The plate's reference sources are the 41 unsaturated and saturated sources in this catalog (66 measurements). The HST proper motions are measured relative to the ONC, so the HST positions propagated from J2015.5 are offset from the Gaia DR3 frame. We measure this offset from the sources in both catalogs with well-behaved astrometric solutions ($\mathrm{RUWE} < 1.4$; \citealt{lindegrenRenormalisingAstrometricChisquare_2018,stassunParallaxSystematicsPhotocenter_2021}) as the $3\sigma$-clipped average difference between the Gaia DR3 and HST positions at the NIRC2 epoch. This yields $(-16.7 \pm 0.4, +1.1 \pm 0.5) \, \mathrm{mas}$ in the east and north directions, which is added to the plate's per-frame translations.

We weight each measurement by the single-frame precision of its class (Section~\ref{sec:nirc2_uncertainties}) added in quadrature to an extra error term that is common to all measurements of a source. This term is determined separately for two groups of reference sources: the 14 proplyds and silhouette disks, which can have optical photocenters offset from the star, and the other 27 sources. Within each group, the east and north values are set so that $\chi^2_\nu = 1$.

To test whether the plate needs terms beyond a plate scale and north-alignment angle, we refit it with each reference source omitted in turn and compute the residual of the omitted source. These two terms give cross-validated rms residuals of $17.7$ and $12.2 \, \mathrm{mas}$ in the east and north directions. Adding the quadratic east term of Equation~(\ref{eq:plate_e}) lowers the east residual to $15.9 \, \mathrm{mas}$ and leaves the north residual nearly unchanged ($12.3 \, \mathrm{mas}$). A full affine fit does not improve on the plate scale and angle ($17.8$ and $12.3 \, \mathrm{mas}$), and a full quadratic fit, with seven more parameters than our plate, lowers the east residual only to $15.2 \, \mathrm{mas}$ while raising the north residual to $12.9 \, \mathrm{mas}$. We therefore fit a plate scale, north-alignment angle, and quadratic east term for the PSF-fit plate.

The adopted plate yields an effective plate scale of $39.669 \pm 0.005 \, \mathrm{mas \, px^{-1}}$, a north-alignment angle of $0.108 \pm 0.005^\circ$, and $c = (-10.5 \pm 2.1)\times10^{-5} \, \mathrm{mas \, px^{-2}}$, which corresponds to an east correction of ${\approx}27 \, \mathrm{mas}$ at the detector edges relative to the center.\footnote{For STORM~58, which lies $4$ and $238 \, \mathrm{px}$ from the detector center in $x$ in the two frames, the correction is ${<}0.01$ and $5.9 \pm 1.2 \, \mathrm{mas}$, respectively.} The uncertainties are jackknife standard errors. The $c$ term also appears in the position differences between the two NIRC2 frames, independent of any reference catalog. With the frames offset by ${\approx}242 \, \mathrm{px}$ in detector $x$, the term produces an east difference between them that varies linearly with $x$. The slope of this difference for the 37 PSF-fit sources in both frames gives $c = (-8.1 \pm 2.1)\times10^{-5} \, \mathrm{mas \, px^{-2}}$, consistent with the plate value to within $0.8\sigma$. The term therefore follows the detector rather than the sky.

\subsubsection{NIRC2 Uncertainties \label{sec:nirc2_uncertainties}}

We estimate the single-frame precision $(\sigma_{\mathrm{meas},E}, \sigma_{\mathrm{meas},N})$ of each class of NIRC2 source from the sources measured in both NIRC2 frames, as the standard deviation of their inter-frame differences divided by $\sqrt{2}$ (Table~\ref{tab:source_classes}). The differences are computed after removing the quadratic east term from the PSF-fit positions. For sources measured in both frames, we adopt the average of the two positions.
These precisions include all scatter that changes between frames, but not errors common to both frames, such as a photocenter offset or a centroid bias from the local PSF or background. We adopt a static term of $\sigma_\mathrm{ref} = 3 \, \mathrm{mas}$ for both plates, which the HST proper motions support for the PSF-fit sources (Section~\ref{sec:validation_hst}).

Two further terms are then added in quadrature: the plate-scale and north-alignment-angle uncertainties of each source's plate, $\sigma_s$ and $\sigma_\theta$ ($0.005 \, \mathrm{mas \, px^{-1}}$ and $0.005^\circ$ for the PSF-fit plate and $0.007 \, \mathrm{mas \, px^{-1}}$ and $0.012^\circ$ for the diffraction-spike plate). The uncertainty of the NIRC2-epoch position of source $i$ is then
\begin{align}
\sigma_{E,i}^2 =
\frac{\sigma_{\mathrm{meas},E,i}^2}{n_i}
+\sigma_{\mathrm{ref}}^2
+\left(E_i\frac{\sigma_s}{s}\right)^2
+\left(N_i\sigma_{\theta}\right)^2
\label{eq:nirc2_err_e}
\end{align}
and
\begin{align}
\sigma_{N,i}^2 =
\frac{\sigma_{\mathrm{meas},N,i}^2}{n_i}
+\sigma_{\mathrm{ref}}^2
+\left(N_i\frac{\sigma_s}{s}\right)^2
+\left(E_i\sigma_{\theta}\right)^2,
\label{eq:nirc2_err_n}
\end{align}
where $n_i$ is the number of NIRC2 frames in which source $i$ is measured. We do not add the ${\approx}4 \, \mathrm{mas}$ uncertainties in the per-frame translations of the PSF-fit plate, which are common to STORM~58 and the comparison sources and largely cancel in the relative motion.

\subsection{JWST/NIRCam Astrometry \label{sec:nircam_astrometry}}

\subsubsection{Position Measurements}

We retrieve all F212N Stage~2 \texttt{cal.fits} files for GTO~1256 from MAST.\footnote{These products were processed with pipeline version CAL\_VER = 2.0.1 and calibration reference data \texttt{jwst\_1535.pmap}.} Astrometry is measured on the \texttt{cal.fits} frames, which remain on the native detector pixel grid. Resampling into the \texttt{i2d.fits} mosaics slightly broadens the PSF and correlates the noise between pixels \citep{fruchterDrizzleMethodLinear_2002}. The pipeline's WCS assignment step applies the detector-specific distortion and filter-offset reference files, so the WCS of each frame includes the optical distortion. We use four exposures that together cover nearly all of the NIRC2 field and measure each source in the detector pixel coordinates of each frame separately. No global background is subtracted; instead, the structured nebular background is modeled locally around each source.

We identify the NIRCam counterpart of each source with NIRC2 astrometry by eye and use their positions as initial guesses for the centroid fits. Of the 69 sources with NIRC2 astrometry, we measure 67 in NIRCam, leaving out two with cores on bright diffraction spikes. Each is measured with one of three methods (Table~\ref{tab:source_classes}).

\textit{Unsaturated sources.} For the 32 sources with unsaturated cores in F212N, we fit a cutout centered on each initial position with a two-dimensional elliptical Gaussian combined with a linearly varying background term. As with the NIRC2 fits, the background term accounts for nebulosity that can change significantly even over small scales. Nonfinite pixels are excluded, and pixels with nonzero data-quality flags are masked when enough unflagged pixels remain for the fit. Each fit is weighted by the pipeline \texttt{ERR} array. The centroid can shift by at most three to six pixels from its initial position, depending on the source. For sources lying on a diffraction spike or other narrow background feature, we reduce the fitting region and, in a few cases, mask the feature.

\textit{Mildly saturated sources.} The 30 sources that are too bright for stable Gaussian fits but fainter than the $\theta^1$~Ori stars are measured from the rotational symmetry of their PSF wings, a simpler analog of the diffraction-spike method. We mask the bright or saturated core, subtract a quadratic background, and compute the centroid by minimizing the difference in normalized intensity between diametrically opposite pixels within an annulus. The adopted center is the median of the centers from several choices of inner and outer annulus radii. Four of these sources, all saturated in NIRC2, instead use one compact annulus each (inner radii of 1.0--$2.5 \, \mathrm{px}$ and outer radii of 5.0--$8.5 \, \mathrm{px}$). Their adopted uncertainties of $2.0$--$3.3 \, \mathrm{mas}$ include the sensitivity of their centers to these radii.

\textit{Diffraction-spike sources.} For the five heavily saturated Trapezium stars, $\theta^1$~Ori~A--E, we instead measure positions from the symmetry of their diffraction spikes (Appendix~\ref{app:spike}). All five also set the translation of the NIRCam positions to Gaia DR3 (Section~\ref{sec:nircam_registration}).

\subsubsection{Registration, Combination, and Gaia DR3 Tie \label{sec:nircam_registration}}

Each measured pixel position is converted to sky coordinates with the distortion-corrected WCS of its frame. We register the four frames to the first NRCB4 frame with a six-parameter affine transformation fit to the sources measured in all four frames. The NIRCam-epoch position of each source is then the average of its registered positions. Its uncertainty in each coordinate is the standard deviation of the registered positions divided by $\sqrt{N}$, where $N$ is the number of frames in which the source is measured. A conservative $2 \, \mathrm{mas}$ floor on these uncertainties accounts for residual distortion, centroiding-model errors, and other systematic effects. As a check on fit quality, the rms scatter of each source's registered positions is at most $5.4 \, \mathrm{mas}$. The four-frame rms scatter of the five Trapezium stars ranges from $1.4$ to $2.6 \, \mathrm{mas}$, consistent with the $1$--$2 \, \mathrm{mas}$ astrometry that \citet{johnsonJwstAdvancedDeep_2026} obtained from diffraction-spike fits to saturated NIRCam sources.

To place the NIRCam sources in an absolute reference frame and validate the diffraction-spike astrometry, we use the Gaia DR3 astrometric solutions for $\theta^1$~Ori~A, B, C, D, and E \citep{gaiacollaborationGaiaDataRelease_2023}. The Gaia DR3 (J2016.0) position of each star is propagated to the mean epoch of the four NIRCam frames (J2022.7485), and its propagated position uncertainty is added in quadrature to the NIRCam measurement uncertainty. We fit a two-parameter translation to these five stars. Because they lie at a common distance \citep[${\approx}390 \, \mathrm{pc}$;][]{dzibDynamicalMassesYoung_2026} within ${\sim}25^{\prime\prime}$ of one another, the translation also absorbs their parallax displacements. The NIRCam$-$Gaia offset is $(+33.23, +22.89) \, \mathrm{mas}$ in the east and north directions, which corresponds to a total shift of $40.4 \, \mathrm{mas}$. An offset of this size is expected given JWST's absolute pointing accuracy of a few tens of milliarcseconds \citep{rigbySciencePerformanceJwst_2023,sohnOteSciencePerformance_2026}. After the translation, the five stars have an rms residual of $2.3 \, \mathrm{mas}$. This translation is then applied to all NIRCam sources; Section~\ref{sec:validation_nircam} tests whether a translation is sufficient.

\subsection{Proper Motions and Their Reference Frame \label{sec:proper_motions}}

We compute the proper motion of each source as
\begin{align}
\boldsymbol{\mu}_i = \frac{\mathbf{r}_{\mathrm{NIRCam},i} - \mathbf{r}_{\mathrm{NIRC2},i}}{\Delta t},
\end{align}
where $\mathbf{r}_{\mathrm{NIRC2},i} = (E_i, N_i)$ is the average NIRC2 position from Section~\ref{sec:nirc2_plates}, $\mathbf{r}_{\mathrm{NIRCam},i}$ is the Gaia-tied NIRCam position projected onto the same tangent plane, and $\Delta t = 18.81 \, \mathrm{yr}$ is the interval between the mean NIRC2 and NIRCam epochs. The uncertainty in each coordinate is
\begin{align}
\sigma_{\mu,i}^2 = \frac{\sigma_{\mathrm{NIRC2},i}^2 + \sigma_{\mathrm{NIRCam},i}^2}{\Delta t^2},
\end{align}
where $\sigma_{\mathrm{NIRC2},i}$ is given by Equations~(\ref{eq:nirc2_err_e}) and (\ref{eq:nirc2_err_n}) and $\sigma_{\mathrm{NIRCam},i}$ is the NIRCam uncertainty from Section~\ref{sec:nircam_registration}.

Both epochs are tied to Gaia DR3, so the proper motions are absolute. A zero-point error at either epoch, such as in the offset between the HST and Gaia DR3 frames, shifts all proper motions equally. It cancels in the motion of STORM~58 relative to the comparison sources and is negligible against the much broader foreground distributions (Section~\ref{sec:results}). We therefore do not include the NIRCam translation uncertainty in $\sigma_{\mu,i}$, as with the per-frame NIRC2 translations (Section~\ref{sec:nirc2_uncertainties}). The nine diffraction-spike sources are not among the comparison sources because they lie on a separate plate from STORM~58 and their proper motions are not independent of Gaia DR3 (Section~\ref{sec:nircam_registration} and Appendix~\ref{app:spike}).

\subsection{Validation \label{sec:validation}}

The NIRC2 classes are fit with different PSF models, and each plate is tied to a limited set of reference sources. A centroid bias that differs between classes or varies across the field could distort the reference frame \citep[e.g.,][]{turriAiropaIiiTesting_2022}, as could an error in the reference catalogs. Where a test changes our measurements, we repeat the full analysis and quote the resulting change in the proper motion of STORM~58 relative to the comparison sources and in the Bayes factors of Section~\ref{sec:results}.

Resampling the undersampled wide-camera frames during distortion correction could bias the centroids. To test this, we repeat all NIRC2 fits on the frames before distortion correction, transform the resulting positions through the same distortion solution, and refit both plates. This shifts the position of STORM~58 by ${\leq}3 \, \mathrm{mas}$ and its proper motion by ${\leq}0.14 \, \mathrm{mas \, yr^{-1}}$ (${<}0.5\sigma$), and changes the Bayes factors by ${\leq}8\%$.

\label{sec:validation_psf}Refitting the unsaturated sources with the elliptical Moffat profile used for saturated sources, without masking their cores, shifts their positions by ${\lesssim}4 \, \mathrm{mas}$ with no common offset, changes the proper motion of STORM~58 by ${<}0.1 \, \mathrm{mas \, yr^{-1}}$, and changes the Bayes factors by ${\leq}5\%$. A PSF that is not centrosymmetric can still shift a fit position by an amount that depends on which part of the PSF the fit weights. We test for this with the brightest unsaturated point sources (nine measurements of six sources, $6^{\prime\prime}$--$14^{\prime\prime}$ from the guide star). Moffat fits to these sources, with their cores masked as for the least saturated sources, are offset from their Gaussian centers by $(-6.4 \pm 1.4, +5.2 \pm 0.9) \, \mathrm{mas}$ in the east and north directions. Symmetric model PSFs injected into the frames and measured in the same way yield offsets below $0.5 \, \mathrm{mas}$. The offsets are present before distortion correction and have the same direction across the field and in both frames. They therefore arise from a mildly asymmetric 2003 PSF.

Most of the reference and comparison sources are saturated and fit with masked Moffat profiles, so this asymmetry displaces STORM~58, which is fit with a Gaussian, relative to them. The corresponding bias in its proper motion relative to the comparison sources is $(-0.26 \pm 0.05, +0.21 \pm 0.04) \, \mathrm{mas \, yr^{-1}}$ if the offset is the same for all saturated sources, and no more than $(-0.60, +0.34) \, \mathrm{mas \, yr^{-1}}$ if it grows with the size of the masked core. Removing this bias would move STORM~58 toward the mean motion of the comparison sources and increase the Bayes factors by 15--29\%. We do not apply this correction, so our membership probabilities are conservative in this respect.

\begin{figure*}
\includegraphics[width=\textwidth]{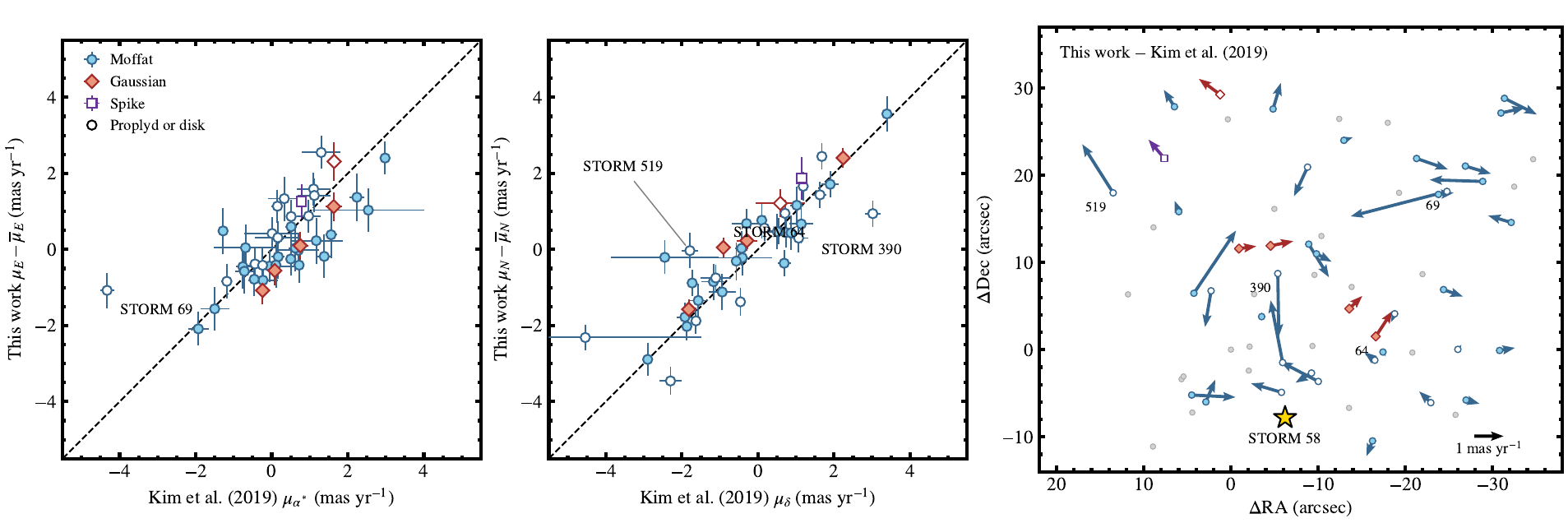}
\caption{Comparison with the HST proper motions of \citet{kimStellarProperMotions_2019} for the 40 comparison sources and one diffraction-spike source in common. The left and center panels compare our proper motions, with the mean motion of the comparison sources removed, against the HST values in the east and north directions. Circles, diamonds, and the square show NIRC2 saturated, unsaturated, and diffraction-spike sources, respectively. Open symbols show proplyds and silhouette disks. Sources that differ by more than $3\sigma$ are labeled. The right panel shows the differences at the position of each source, with comparison sources that lack an HST counterpart in gray. The differences show no common pattern across the field.}
\label{fig:hst_comparison}
\end{figure*}

\label{sec:validation_hst}We compare our proper motions with the HST proper motions of \citet{kimStellarProperMotions_2019} for the 40 comparison sources in common (35 saturated and five unsaturated; Figure~\ref{fig:hst_comparison}). The HST proper motions are measured relative to the ONC over baselines of up to $20 \, \mathrm{yr}$. The PSF-fit plate is tied to the HST positions of these sources, so this comparison tests for errors left by the seven-parameter plate solution (Equations~(\ref{eq:plate_e}) and (\ref{eq:plate_n})), including any that vary across the field. The differences vary from source to source with no common pattern across the field, and their rms values of $0.90$ and $0.82 \, \mathrm{mas \, yr^{-1}}$ exceed the quoted uncertainties ($\chi^2_\nu = 2.7$ and $2.6$). The excess comes from the 14 proplyds and silhouette disks; for the other 26 sources, $\chi^2_\nu = 1.13$ and $1.32$, consistent with our adopted $\sigma_\mathrm{ref} = 3 \, \mathrm{mas}$. We thus find that our adopted uncertainties account for the errors left by the plate solution, which supports the uncertainty we quote for the proper motion of STORM~58. \label{sec:validation_nircam}Finally, a translation suffices to tie the NIRCam positions to Gaia DR3. For all 20 Gaia DR3 sources with proper motions in our catalog, a linear fit to the differences between the Gaia-tied NIRCam positions and the propagated Gaia DR3 positions yields a scale difference of $(-0.2 \pm 0.4)\times10^{-4}$ and a rotation of $0.003 \pm 0.003^\circ$ beyond the translation.

\section{Results \label{sec:results}}
\begin{figure*}
\includegraphics[width=\textwidth]{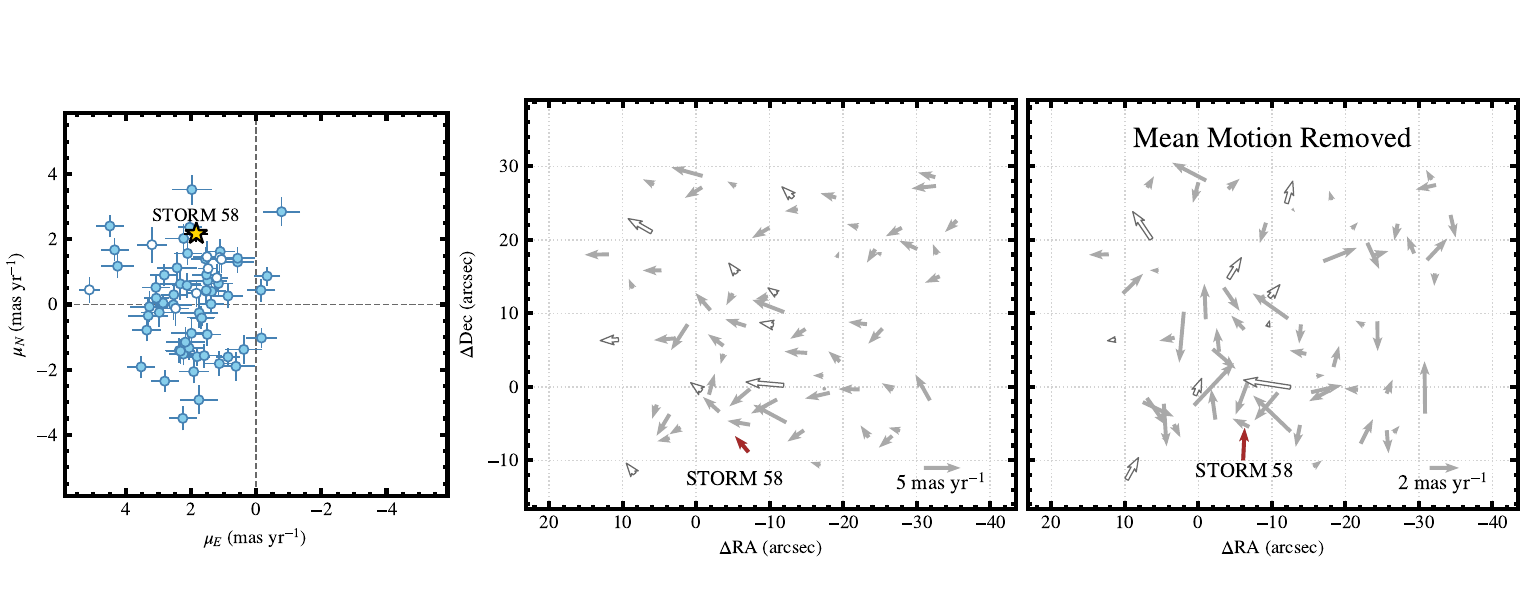}
\caption{Proper motions of STORM~58 and the 66 other sources with astrometry in both the NIRC2 and NIRCam imaging. The left panel shows the proper motion of STORM~58 (yellow star) against the 57 comparison sources (filled blue circles) and the nine NIRC2 diffraction-spike sources (open circles), which are not used in the membership comparison (Section~\ref{sec:proper_motions}). The center and right panels show the proper motion of STORM~58 (red) and the comparison sources at their positions in the field. The center panel shows the measured proper motions; the right panel shows them with the weighted mean motion of the comparison sources removed and the arrows drawn at twice the scale. Hollow arrows mark the nine diffraction-spike sources. STORM~58 moves ${\approx}2 \, \mathrm{mas \, yr^{-1}}$ north of the mean motion of the comparison sources.}
\label{fig:pm_comp}
\end{figure*}

Figure~\ref{fig:pm_comp} shows the proper motion of STORM~58 against the 57 comparison sources (Section~\ref{sec:proper_motions}) and the nine diffraction-spike sources that we leave out of the comparison. We measure a proper motion of $\boldsymbol{\mu}_\mathrm{STORM \, \mathrm{58}} = (\mu_{\mathrm{STORM \, \mathrm{58}},E}, \mu_{\mathrm{STORM \, \mathrm{58}},N}) = (1.8 \pm 0.4, 2.2 \pm 0.3) \, \mathrm{mas \, yr^{-1}}$. The comparison sources have a weighted mean proper motion of $\overline{\boldsymbol{\mu}} = (\overline{\mu}_E, \overline{\mu}_N) = (1.9 \pm 0.2, 0.0 \pm 0.2) \, \mathrm{mas \, yr^{-1}}$ and a dispersion of $\Sigma = (\Sigma_E, \Sigma_N) = (1.11 \pm 0.11, 1.39 \pm 0.12) \, \mathrm{mas \, yr^{-1}}$. The proper motions of all 67 sources are listed in Appendix~\ref{app:proper_motions}.

\subsection{Ruling Out a Foreground Interloper \label{sec:foreground}}
Here, we test the hypothesis that STORM~58 is an ONC member ($H_\mathrm{ONC}$) against the background ($H_\mathrm{BG}$) and foreground ($H_\mathrm{FG}$) scenarios.  
We address the background scenario in Section \ref{sec:background}. In this section, we assume that $P(H_\mathrm{BG})$ is negligible and compare only the ONC and foreground scenarios, such that $P(H_\mathrm{ONC}) + P(H_\mathrm{FG}) = 1$. The probability of ONC membership given the position $\mathbf{x}$ and proper motion $\boldsymbol{\mu}$ of STORM~58 is
\begin{align}
P(H_{\mathrm{ONC}} \mid \mathbf{x}, \boldsymbol{\mu})
&=
\frac{
P(\mathbf{x}, \boldsymbol{\mu} \mid H_{\mathrm{ONC}})
P(H_{\mathrm{ONC}})
}{
P(\mathbf{x}, \boldsymbol{\mu})
}.
\end{align}
We define $\pi_\mathrm{ONC}(\mathbf{x}) \equiv P(H_\mathrm{ONC} \mid \mathbf{x})$ as the prior probability of ONC membership given the sky position of STORM~58, such that
\begin{equation}
P(H_{\rm ONC}\mid \mathbf{x},\boldsymbol{\mu})
=
\frac{
\mathcal{L}_{\rm ONC}(\boldsymbol{\mu}\mid\mathbf{x})\,
\pi_{\rm ONC}(\mathbf{x})
}{
\begin{aligned}
&\mathcal{L}_{\rm ONC}(\boldsymbol{\mu}\mid\mathbf{x})\,
\pi_{\rm ONC}(\mathbf{x})\\
&\quad+
\mathcal{L}_{\rm FG}(\boldsymbol{\mu}\mid\mathbf{x})\,
[1-\pi_{\rm ONC}(\mathbf{x})]
\end{aligned}
}.
\end{equation}
Equivalently, in terms of the Bayes factor $K_\mathrm{ONC} \equiv \mathcal{L}_{\rm ONC} / \mathcal{L}_{\rm FG}$,
\begin{align}
P(H_{\rm ONC}\mid\mathbf{x},\boldsymbol{\mu})
=
\frac{
\pi_{\rm ONC}(\mathbf{x})K_{\rm ONC}
}{
\pi_{\rm ONC}(\mathbf{x})K_{\rm ONC}
+
1-\pi_{\rm ONC}(\mathbf{x})
}.
\end{align}
Values of $K_\mathrm{ONC} > 1$ favor the ONC hypothesis over the foreground hypothesis. 
For the position-based prior $\pi_\mathrm{ONC}(\mathbf{x})$,
\citet{limbachStormsAreBrewing_2026} scale source counts from a less crowded reference field to estimate at most ${\sim}27$ possible background or foreground contaminants among the ${\sim}500{-}600$ sources detected in the GO~8155 field. This implies an ONC-membership probability of ${\gtrsim}95\%$ for a randomly selected source, which is likely conservative for STORM~58 given its position in the densest part of the field.

\begin{figure*}
\includegraphics[width=\textwidth]{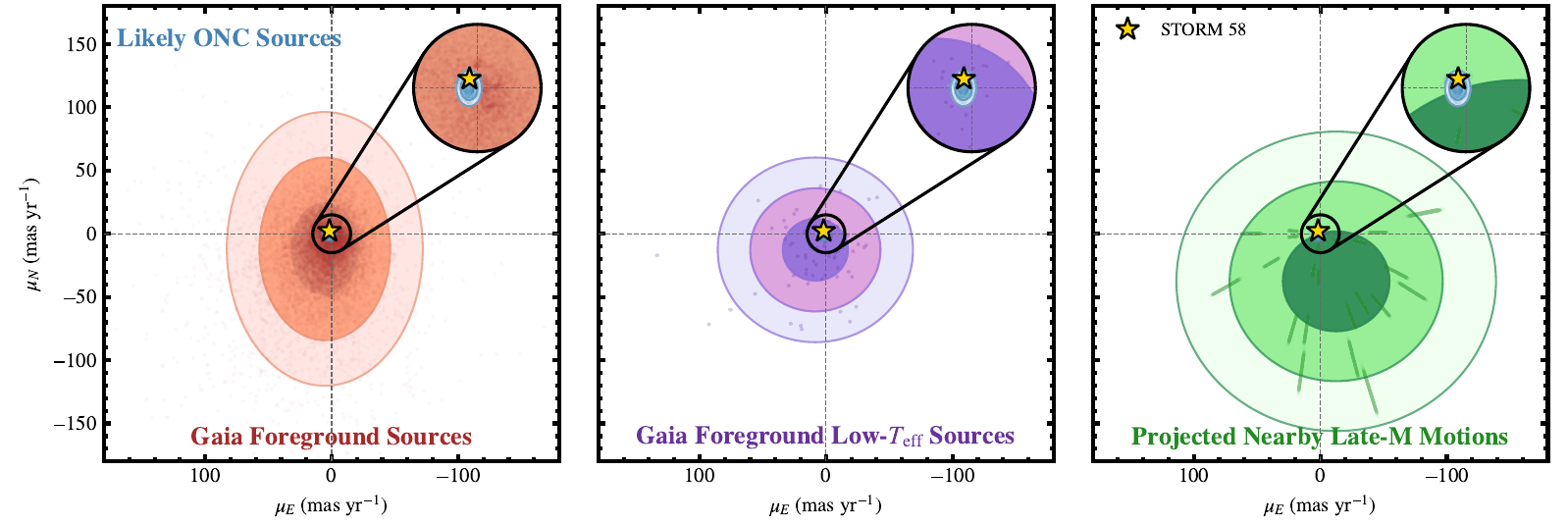}
\caption{Proper motion of STORM~58 (star) compared with the 57 comparison sources (blue; Section~\ref{sec:proper_motions}) and three foreground samples. The left panel shows Gaia DR3 foreground sources within a 1--$5^\circ$ annulus around the ONC (orange). The center panel shows cool Gaia DR3 foreground sources at 155--$204 \, \mathrm{pc}$ (purple). The right panel shows nearby ultracool dwarfs with effective temperatures similar to that of STORM~58, projected onto the line of sight and distance that STORM~58 would have as a field source (green). Shaded regions show Gaussian $1\sigma$, $2\sigma$, and $3\sigma$ contours, and each inset shows a zoom-in with a radius of $15 \, \mathrm{mas \, yr^{-1}}$. STORM~58 lies ${\approx}1.5\sigma$ from the mean ONC motion and within ${\approx}1\sigma$ of the mean of each foreground sample. However, the foreground distributions are ${\sim}20{-}40$ times broader than the ONC distribution in each axis, so the ONC likelihood at the proper motion of STORM~58 is 155--580 times higher.  \label{fig:fg_comp_sample_proper_motions}}

\end{figure*}

We model the ONC likelihood as
\begin{align}
\mathcal{L}_\mathrm{ONC} = \mathcal{N}\!\left(
\boldsymbol{\mu}_\mathrm{STORM\, 58}
\mid
\overline{\boldsymbol{\mu}}_\mathrm{ONC},
\boldsymbol{\Sigma}_\mathrm{ONC}
\right),
\end{align}
where $\boldsymbol{\mu}_\mathrm{STORM\, 58}$ is the measured proper motion between the 2003 NIRC2 and 2022 JWST imaging, $\overline{\boldsymbol{\mu}}_\mathrm{ONC}$ is the mean proper motion of the 57 comparison sources (Section~\ref{sec:proper_motions}), and $\boldsymbol{\Sigma}_\mathrm{ONC}$ is their proper-motion dispersion.
Similarly, we model the foreground likelihood as
\begin{align}
\mathcal{L}_\mathrm{FG} = \mathcal{N}\!\left(
\boldsymbol{\mu}_\mathrm{STORM\, 58}
\mid
\overline{\boldsymbol{\mu}}_\mathrm{FG},
\boldsymbol{\Sigma}_\mathrm{FG}
\right),
\end{align}
where $\overline{\boldsymbol{\mu}}_\mathrm{FG}$ is the mean proper motion of a sample of foreground sources and $\boldsymbol{\Sigma}_\mathrm{FG}$ is its proper-motion dispersion. We consider three foreground samples that increasingly match the effective temperature of STORM~58 (Figure~\ref{fig:fg_comp_sample_proper_motions}). First, as a conservative, $T_\mathrm{eff}$-agnostic sample, we query Gaia DR3 \citep{gaiacollaborationGaiaDataRelease_2023} for all sources within a $1{-}5^{\circ}$ annulus centered on $\theta^1$~Ori~C. We select sources with well-behaved astrometric solutions ($\mathrm{RUWE} < 1.4$; \citealt{lindegrenRenormalisingAstrometricChisquare_2018,stassunParallaxSystematicsPhotocenter_2021}) that lie securely in the foreground of the ONC, ${\omega} - 3 \sigma_\omega > 2.57 \, \mathrm{mas}$, where the parallax threshold is based on the ONC distance of $d_\mathrm{ONC} = 388.5 \pm 1.7 \, \mathrm{pc}$ ($\omega_\mathrm{ONC} = 2.57 \pm 0.01 \, \mathrm{mas}$) from \citet{dzibDynamicalMassesYoung_2026}. This yields 16,177 sources.

\begin{figure*}
\includegraphics[width=\textwidth]{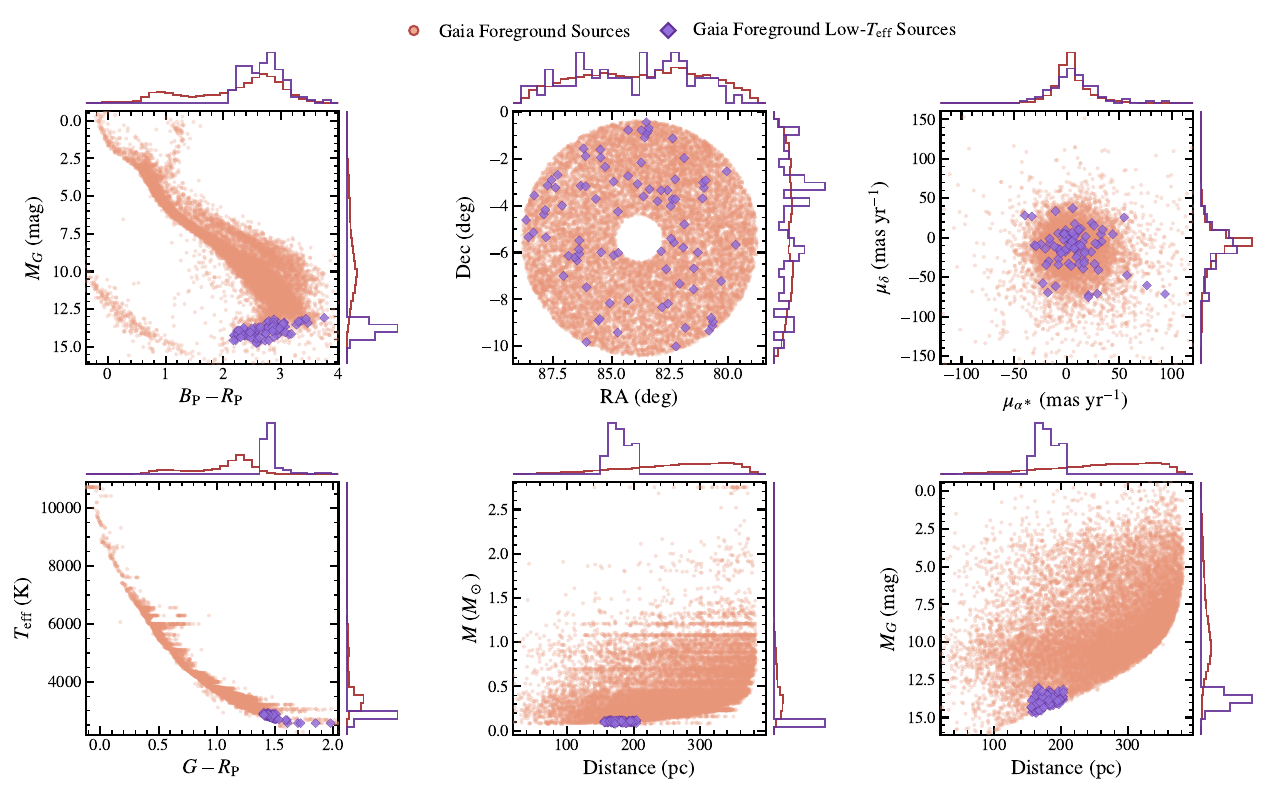}
\caption{Properties of the two Gaia DR3 foreground comparison samples: an inclusive sample of all stars securely in the foreground of the ONC with well-behaved astrometric solutions (red), and a sample of low-$T_\mathrm{eff}$ (${\sim}$mid-M) objects at 155--$204 \, \mathrm{pc}$ (purple) that approximates ultracool dwarfs at the distances STORM~58 would have as a field interloper. Masses and effective temperatures are interpolated from the updated \citet{pecautIntrinsicColorsTemperatures_2013} table.\footnote{\href{https://www.pas.rochester.edu/\~emamajek/EEM\_dwarf\_UBVIJHK\_colors\_Teff.txt}{https://www.pas.rochester.edu/\textasciitilde{}emamajek/EEM\_dwarf\_UBVIJHK\_colors\_Teff.txt}} \label{fig:fg_comp_sample_props}}

\end{figure*}

Second, we isolate a sample of Gaia DR3 sources that better represents a foreground interloper with an SED comparable to that of STORM~58. To estimate the properties of an interloper, we use the $T_\mathrm{eff}$ and radius from the SED fit without a disk or extinction, which best represents the effective temperature that a field interloper would have ($T_\mathrm{eff} = 1991^{+54}_{-36}\,\mathrm{K}$; \citealt{ashtariStormsAreBrewing_2026}). At the ONC's distance of ${\approx}390 \, \mathrm{pc}$, the disk- and extinction-free SED analysis of STORM~58 yields a radius of $2.01^{+0.08}_{-0.10} \, R_\mathrm{Jup}$. For this $T_\mathrm{eff}$, interpolating \citet{baraffeNewEvolutionaryModels_2015} evolutionary models to a field age of $4 \, \mathrm{Gyr}$ produces a radius of $0.893^{+0.003}_{-0.001} \, R_\mathrm{Jup}$. From the radius--distance scaling, a field-age interloper would lie at $173^{+9}_{-7} \, \mathrm{pc}$, with a 99.7\% ($3\sigma$) confidence interval of 155--$204 \, \mathrm{pc}$. Objects as cool as STORM~58 are too faint for Gaia at these distances, so we instead select the coolest objects that Gaia can reliably recover. We choose the photometric cuts using 760 single field M6--L1 dwarfs from the UltracoolSheet \citep{bestHawaiiInfraredParallax_2020}. These objects generally have $G{-}R_p > 1.4\, \mathrm{mag}$ and $M_G \gtrsim 13\, \mathrm{mag}$. Gaia generally provides astrometric solutions for objects with $G < 21 \, \mathrm{mag}$ \citep{lindegrenGaiaEarlyData_2021}, corresponding to $M_G < 15.0\, \mathrm{mag}$ at $155 \, \mathrm{pc}$ or $M_G < 14.5 \, \mathrm{mag}$ at $204 \, \mathrm{pc}$. Of these 760 ultracool dwarfs, 171 (22.5\%) and 98 (12.9\%) have $M_G < 15.0$ and $M_G < 14.5 \, \mathrm{mag}$, respectively, both with a median spectral type of M7. Thus, we are limited to selecting mainly mid-M dwarfs at these distances. Applying cuts of $G{-}R_p > 1.4\, \mathrm{mag}$, $M_G > 13\, \mathrm{mag}$, and $d = 155{-}204 \, \mathrm{pc}$ to the above sample of Gaia DR3 sources yields 85 sources. Figure \ref{fig:fg_comp_sample_props} shows the properties of these samples.

Finally, we consider the expected proper-motion distribution of ultracool dwarfs with effective temperatures similar to that of STORM~58. We select 23 single, field-age objects within $5\sigma$ of the STORM~58 $T_\mathrm{eff}$ ($1811 \, \mathrm{K} \leq T_\mathrm{eff} \leq 2261 \, \mathrm{K}$) that have measured radial velocities, parallaxes, and proper motions, along with their uncertainties. For each object, we compute its $UVW$ space velocity and project it along the line of sight toward STORM~58. We then compute tangent-plane proper motions by Monte Carlo sampling the field-analog distance distribution ($173^{+9}_{-7} \, \mathrm{pc}$). This yields a mean proper motion of $\overline{\boldsymbol{\mu}}_\mathrm{FG} \approx (-13 \pm 10, -38 \pm 9) \, \mathrm{mas \, yr^{-1}}$ and a dispersion of $\boldsymbol{\Sigma}_\mathrm{FG} \approx (42 \pm 8, 39 \pm 6) \, \mathrm{mas \, yr^{-1}}$.

Assuming that the comparison sources are predominantly ONC members, we adopt their mean proper motion and intrinsic dispersion for $\mathcal{L}_\mathrm{ONC}$. Comparing this against $\mathcal{L}_\mathrm{FG}$ for the $T_\mathrm{eff}$-agnostic Gaia sample, the low-$T_\mathrm{eff}$ Gaia sample, and the projected ultracool-dwarf proper motions yields Bayes factors $K_\mathrm{ONC}$ of 201, 155, and 580, respectively. For an uninformative prior (equal ONC and foreground prior probabilities), these correspond to ONC-membership probabilities of $99.51\%$, $99.36\%$, and $99.83\%$. For our sky-position prior of $\pi_\mathrm{ONC}(\mathbf{x}) \geq 95\%$, the membership probabilities are ${>}99.97\%$, ${>}99.96\%$, and ${>}99.99\%$, respectively. We therefore conclude that the probability of ONC membership over the foreground scenario is ${>}99.9\%$.

\begin{figure*}
\begin{minipage}[t]{0.485\textwidth}\vspace{0pt}
\includegraphics[width=\columnwidth]{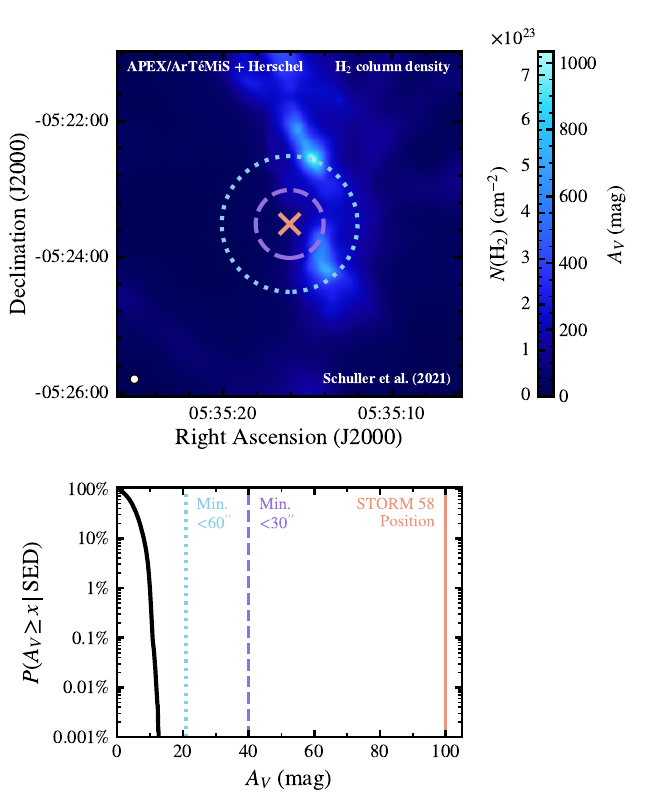}
\caption{Extinction through OMC-1 and toward STORM~58. \emph{Top:} H$_2$ column-density map from combined APEX/ArT\'eMiS and Herschel submillimeter imaging of OMC-1 \citep{schullerProbingStructureMassive_2021}. The corresponding $A_V$ from Equation \ref{eq:nh2_av} is shown on the color bar. The red cross marks the position of STORM~58. The dashed purple and dotted blue circles mark radii of $30^{\prime\prime}$ and $60^{\prime\prime}$ around STORM~58. The filled circle in the lower left shows the ${\sim}8^{\prime\prime}$ resolution of the map. \emph{Bottom:} Constraints on the line-of-sight extinction toward STORM~58. The curve shows the fraction of the posterior of our SED retrieval with the original priors (Section~\ref{sec:background}) at or above a given $A_V$. The vertical lines mark the extinction through OMC-1 at the position of STORM~58 (solid red; $A_V = 99.8 \, \mathrm{mag}$) and the minimum extinction within $30^{\prime\prime}$ (dashed purple; $40.0 \, \mathrm{mag}$) and $60^{\prime\prime}$ (dotted blue; $20.9\, \mathrm{mag}$). The posterior falls below 0.1\% at $A_V = 10.8 \, \mathrm{mag}$, less than the minimum extinction within $60^{\prime\prime}$ and far less than that at the position of STORM~58. This rules out a background source behind OMC-1.}
\label{fig:extinction}
\end{minipage}
\hfill
\begin{minipage}[t]{0.485\textwidth}\vspace{0pt}
\includegraphics[width=0.95\columnwidth]{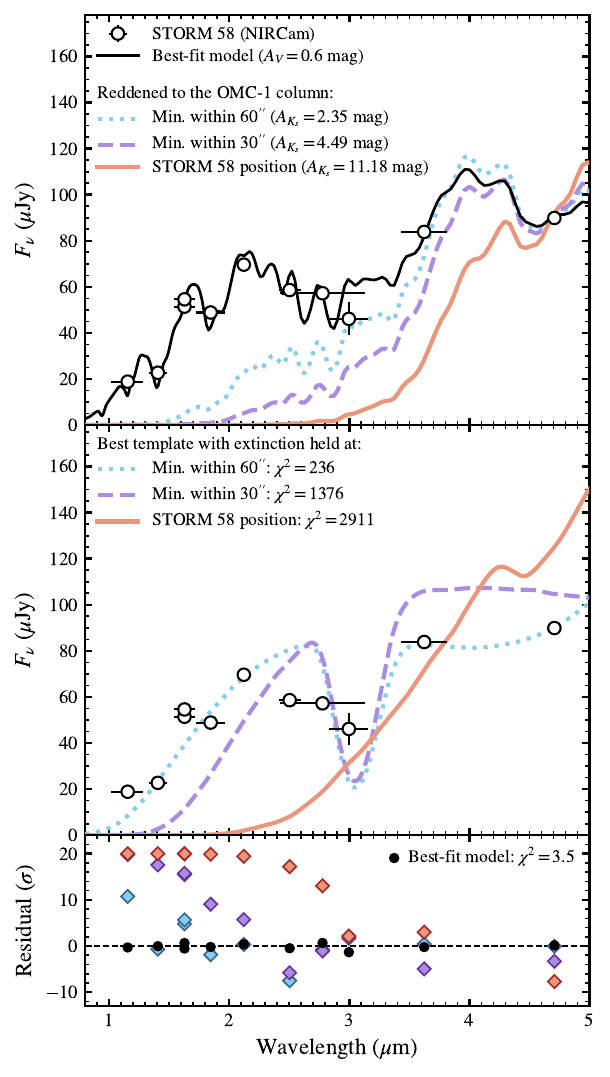}
\caption{SED of STORM~58 compared with the extinction of a source behind OMC-1. \emph{Top:} The maximum-likelihood retrieval model (black; $A_V = 0.6 \, \mathrm{mag}$) and the 11 NIRCam points (white circles), with horizontal bars showing the filter widths. The photosphere of this model is reddened with the \citet{gordonOneRelationAll_2023} $R_V = 3.1$ law to the cloud column at the minimum within $60^{\prime\prime}$ (dotted blue; $A_{K_s} = 2.35 \, \mathrm{mag}$), the minimum within $30^{\prime\prime}$ (dashed purple; $4.49 \, \mathrm{mag}$), and the position of STORM~58 (solid red; $11.18 \, \mathrm{mag}$), and scaled to the observed F470N flux. \emph{Middle:} The best template fit with the extinction held at each column, minimized over template classes, extinction laws, a free $3 \, \mathrm{\mu m}$ ice band, and a hot-dust excess. \emph{Bottom:} Residuals of these fits (diamonds) and of the retrieval model (black circles), in units of the uncertainties used in the fits. The template fits reach $\chi^2 \geq 236$ for the 11 points, compared with $\chi^2 = 3.5$ for the retrieval. All model spectra are smoothed to $R \approx 30$.\label{fig:sed_extinction}}
\end{minipage}
\end{figure*}

\subsection{Ruling Out a Background Source \label{sec:background}}
The proper motion cannot exclude distant background stars: the ONC moves close to Galactic rotation, so disk stars far behind it along this line of sight have similar proper motions. For standard disk kinematics \citep{bensbyExploringMilkyWay_2014} and Galactic rotation \citep{bland-hawthornGalaxyContextStructural_2016,reidTrigonometricParallaxesHighmass_2019}, the Bayes factor for ONC membership against a field star at a fixed distance falls below 10 beyond ${\approx}0.7 \, \mathrm{kpc}$ for the thin disk and ${\approx}1.7 \, \mathrm{kpc}$ for the thick disk. To rule out a background source, we instead compare the extinction toward STORM~58 with that expected for a source behind OMC-1 at the same position.

To avoid presupposing membership, we measure the extinction from the shape of the SED of STORM~58, without fixing its age, distance, or surface gravity. Following \citet{limbachStormsAreBrewing_2026}, we fit the 11 NIRCam photometric points between 1.15 and $4.7 \, \mathrm{\mu m}$ compiled by \citet{ashtariStormsAreBrewing_2026} with the \texttt{POSEIDON} retrieval code \citep{macdonaldHd209458bNew_2017,macdonaldPoseidonMultidimensionalAtmospheric_2023}. The model is a cloud-free H$_2$--He atmosphere with free molecular abundances, photospheric temperature $T_\mathrm{phot}$, radius, and $\log g$, reddened with the \citet{gordonOneRelationAll_2023} extinction law and with an optional blackbody disk excess. We do not interpret these atmospheric parameters; they only give the model the freedom to match the SED. The posterior is sampled with \texttt{dynesty} \citep{speagleDynestyDynamicNested_2020}, first with the priors of \citet{limbachStormsAreBrewing_2026}, which fix the distance at $390 \, \mathrm{pc}$ and $R_V = 3.1$ and restrict $3.2 \leq \log g \leq 3.7$ and $A_V \leq 20 \, \mathrm{mag}$. These priors are then relaxed, one at a time and all together, to $A_V \leq 150 \, \mathrm{mag}$, $\log g \leq 5.5$, a distance of $370$--$410$ or $100$--$5000 \, \mathrm{pc}$, and $2.3 \leq R_V \leq 5.6$, with and without the disk.

With the original priors, the 99.9th percentile of the $A_V$ posterior is $10.8 \, \mathrm{mag}$ (Figure~\ref{fig:extinction}, bottom), and across all prior variants it is at most $12.5 \, \mathrm{mag}$. The distance, $\log g$, and $R_V$ fill their priors while the $A_V$ posterior barely changes, with the distance trading only against the radius. The extinction limit is therefore set by the shape of the SED, not by the assumed distance, gravity, or extinction law.

The extinction from giant molecular clouds in Orion is highly structured \citep[e.g.,][]{lombardiHerschelplanckDustOpticaldepth_2014}. To estimate the extinction expected for a background source behind OMC-1 at the position of STORM~58, we use the H$_2$ column-density maps of \citet{schullerProbingStructureMassive_2021}, which combine Herschel observations with higher-resolution APEX/ArT\'eMiS submillimeter imaging to reach ${\sim}8^{\prime\prime}$ resolution (see Figure \ref{fig:extinction}, top). We then convert the column density $N_{\mathrm{H_2}}$ to visual extinction using
\begin{align}
A_V = 1.38\times10^{-21}\,N_{\mathrm{H_2}}\, \mathrm{mag},
\label{eq:nh2_av}
\end{align}
where $N_{\mathrm{H_2}}$ is in units of $\mathrm{cm^{-2}}$. This equation assumes the dust-opacity prescription adopted by \citet{schullerProbingStructureMassive_2021}, the calibration between $K$-band extinction $A_K$ and $850\, \mathrm{\mu m}$ optical depth in Orion A from \citet{lombardiHerschelplanckDustOpticaldepth_2014}, and $A_K/A_V=0.112$ \citep{riekeInterstellarExtinctionLaw_1985}. This yields $A_V = 99.8 \, \mathrm{mag}$ at the position of STORM~58. The conversion is the main uncertainty: its calibration was derived at coarser resolution and much lower optical depth. The extinction law of our retrieval and standard $N_\mathrm{H}/A_V$ ratios \citep{bohlinSurveyInterstellarLalpha_1978,guverRelationOpticalExtinction_2009} give $A_V \approx 66$--$107 \, \mathrm{mag}$. This is at least five times our extinction limit. Extinction maps built from background stars saturate at such columns \citep{scandariatoExtinctionMapOmc1_2011,rezaeikh.Detailed3dStructure_2020}. The map does not resolve structure below ${\sim}8^{\prime\prime}$, so we also consider the lowest column within $60^{\prime\prime}$, $A_V = 20.9 \, \mathrm{mag}$ (14--$22 \, \mathrm{mag}$ across these conversions), which exceeds the limit by less than the conversion uncertainty.

The retrieval cannot represent reddened giants, early-type stars, or old field dwarfs, so we also fit the photometry with reddened PHOENIX models \citep{allardModelsVerylowmassStars_2012} of K and M giants, B--F dwarfs, and old M dwarfs, and with Sonora field-gravity brown dwarfs \citep{marleySonoraBrownDwarf_2021,morleySonoraSubstellarAtmosphere_2024}. The fits allow $A_V \leq 160 \, \mathrm{mag}$ with the \citet{gordonOneRelationAll_2023} law for $R_V = 3.1$--$5.5$ or the dense-cloud grain model of \citet{weingartnerDustGrainSize_2001}, a hot-dust excess, and a free $3 \, \mathrm{\mu m}$ ice band. Their extinctions are quoted as $A_{K_s}$, which changes little with $R_V$ and is the band of the dust-map calibration. Reddened early-type stars cannot reproduce the H$_2$O absorption at 1.4 and 2.7--$3.0 \, \mathrm{\mu m}$ ($\chi^2 \geq 107$ for 11 points, compared with 3.5 for the retrieval). Cool giants and field brown dwarfs can match the SED, but only with $A_{K_s} \leq 1.05 \, \mathrm{mag}$. The extinction through OMC-1 at the position of STORM~58 is $A_{K_s} = 11.2 \, \mathrm{mag}$. Holding the extinction at even the minimum within $60^{\prime\prime}$, $A_{K_s} = 2.35 \, \mathrm{mag}$, gives $\chi^2 \geq 236$ for all classes (Figure~\ref{fig:sed_extinction}). We therefore conclude that STORM~58 is not a background source viewed through OMC-1.

Neither this argument nor the proper motion (Section~\ref{sec:foreground}) assumes the youth or planetary mass of STORM~58. Together, they establish ONC membership, which justifies the cluster distance and age that \citet{limbachStormsAreBrewing_2026} adopt to derive a mass. These tests exclude field objects in front of and behind the cluster but not a non-member within the cluster volume, which the source-density prior $\pi_\mathrm{ONC}(\mathbf{x})$ accounts for (Section~\ref{sec:foreground}).

\section{Summary \label{sec:summary}}

In this work, we recovered the candidate exomoon host STORM~58 in archival 2003 Keck/NIRC2 wide-camera imaging of the Trapezium cluster. Combined with 2022 JWST/NIRCam astrometry, these observations yielded a proper motion of $(\mu_E,\mu_N)=(1.8\pm0.4,\,2.2\pm0.3)\,\mathrm{mas\,yr^{-1}}$ over an $18.8 \, \mathrm{yr}$ baseline. Its motion lies ${\approx}1.5\sigma$ from the mean motion of the 57 comparison sources. Assuming that this comparison population consists predominantly of ONC members, we found Bayes factors of 155--580 favoring ONC membership over three empirical foreground populations, corresponding to a membership probability of ${>}99.9\%$ for a conservative prior on the expected contamination rate at STORM~58's position.

The extinction toward STORM~58 independently tests whether it could be a background source. The shape of its SED limits the extinction to $A_V < 10.8 \, \mathrm{mag}$ (99.9th percentile), or at most $12.5 \, \mathrm{mag}$ when the distance, surface gravity, and extinction law are left free. This lies well below the extinction inferred from submillimeter dust maps through OMC-1, $A_V \approx 66$--$107 \, \mathrm{mag}$ at the position of STORM~58. Template fits exclude reddened giants, early-type stars, and field dwarfs even at the lowest column within $60^{\prime\prime}$ of the source. This comparison rules out STORM~58 as a background source at any distance, including distant disk stars with ONC-like proper motions.

Together, these results establish STORM~58 as a bona-fide ONC member and support its inferred youth and planetary mass. If its dimming events are confirmed as transits, STORM~58 would offer a view of newly formed satellites. Additional monitoring will be needed to distinguish candidate exomoon transits from compelling alternatives such as dust occultations \citep{vanderburgStormsAreBrewing_2026}. More broadly, this work demonstrates how archival AO imaging combined with JWST astrometry can test the membership of faint candidates in young clusters.

\begin{acknowledgments}
We thank the anonymous referee for a thorough report that improved this paper. K.F. acknowledges support through the NASA Hubble Fellowship grant HST-HF2-51574.001-A, awarded by the Space Telescope Science Institute, which is operated by the Association of Universities for Research in Astronomy, Inc., for NASA under contract NAS5-26555. Some of the data presented herein were obtained at Keck Observatory, which is a private 501(c) 3 non-profit organization operated as a scientific partnership among the California Institute of Technology, the University of California, and the National Aeronautics and Space Administration. The Observatory was made possible by the generous financial support of the W. M. Keck Foundation.
This research has made use of the Keck Observatory Archive (KOA), which is operated by the W. M. Keck Observatory and the NASA Exoplanet Science Institute (NExScI), under contract with the National Aeronautics and Space Administration.
This work is based in part on observations made with the NASA/ESA/CSA James Webb Space Telescope. The data were obtained from the Mikulski Archive for Space Telescopes (MAST) at the Space Telescope Science Institute, which is operated by the Association of Universities for Research in Astronomy, Inc., under NASA contract NAS 5-03127 for JWST. These observations are associated with program GTO~\#1256. The specific JWST/NIRCam observations analyzed in this work can be accessed via \dataset[https://doi.org/10.17909/qb1v-fc62]{https://doi.org/10.17909/qb1v-fc62}. This work has made use of data from the European Space Agency (ESA) mission \emph{Gaia} (\url{https://www.cosmos.esa.int/gaia}), processed by the \emph{Gaia} Data Processing and Analysis Consortium (DPAC; \url{https://www.cosmos.esa.int/web/gaia/dpac/consortium}). Funding for DPAC has been provided by national institutions, in particular the institutions participating in the \emph{Gaia} Multilateral Agreement.
This work has benefited from The UltracoolSheet at \url{http://bit.ly/UltracoolSheet}, maintained by Will Best, Trent Dupuy, Michael Liu, Rob Siverd, and Zhoujian Zhang, and developed from compilations by \citet{dupuyHawaiiInfraredParallax_2012}, \citet{dupuyDistancesLuminositiesTemperatures_2013}, \citet{liuHawaiiInfraredParallax_2016}, \citet{bestPhotometryProperMotions_2018}, and \citet{bestVolumelimitedSampleL0t8_2021}.

The authors wish to recognize and acknowledge the very significant cultural role and reverence that the summit of Maunakea has always had within the Native Hawaiian community. We are most fortunate to have the opportunity to conduct observations from this mountain.

\textbf{AI Assistance Statement.} K. Franson used Codex (OpenAI) and Claude (Anthropic), primarily with the GPT-5.6 Sol, GPT-5.6 Luna, Opus 5/5.5, and Fable 5.2 models, to assist with the development of analysis scripts, manuscript editing, and proof-reading. M.A. Limbach used LLMs (ChatGPT 5.6 Sol) for coding support with scripts and refining code. All scientific methodology, analysis, interpretation, and conclusions are the authors' own. K. Franson independently reviewed and verified all AI-generated code and outputs and takes responsibility for the integrity and accuracy of this work.
\end{acknowledgments}

\facilities{JWST (NIRCam), Keck:II (NIRC2)}

\software{\texttt{JWST Calibration Pipeline} \citep{bushouseJwstCalibrationPipeline_2026}, \texttt{CRDS} \citep{greenfieldCalibrationReferenceData_2016}, \texttt{ccdproc} \citep{craigAstropyCcdprocV130post1_2017}, \texttt{rain} \citep{fruchterDrizzleMethodLinear_2002}, \texttt{astroquery} \citep{ginsburgAstroqueryAstronomicalWebquerying_2019}, \texttt{SAOImageDS9} \citep{joyeNewFeaturesSaoimage_2003}, \texttt{PyERFA} \citep{kerkwijkLiberfaPyerfaV170_2020}, \texttt{reproject} \citep{robitailleReprojectAstronomicalImage_2018}, \texttt{colorcet} \citep{kovesiGoodColourMaps_2015}, \texttt{Astropy} \citep{astropycollaborationAstropyCommunityPython_2013,astropycollaborationAstropyProjectBuilding_2018,astropycollaborationAstropyProjectSustaining_2022}, \texttt{pandas} \citep{mckinneyDataStructuresStatistical_2010}, \texttt{Matplotlib} \citep{hunterMatplotlib2dGraphics_2007}, \texttt{NumPy} \citep{harrisArrayProgrammingNumpy_2020}, \texttt{POSEIDON} \citep{macdonaldPoseidonMultidimensionalAtmospheric_2023}, \texttt{dynesty} \citep{speagleDynestyDynamicNested_2020}, \texttt{dust\_extinction} \citep{gordonDustExtinctionInterstellar_2024}, \texttt{SciPy} \citep{virtanenScipy10Fundamental_2020}}

\appendix

\section{Proper Motion Measurements\label{app:proper_motions}}
Table \ref{tab:proper_motions} lists the proper motions of STORM~58 and the 66 other sources with astrometry in both the 2003 Keck/NIRC2 and 2022 JWST/NIRCam imaging, along with their NIRCam-epoch positions and the astrometric method used for each source in each epoch. STORM~58 is listed in the first row. The nine sources measured with diffraction-spike symmetry in NIRC2 (S) are not among the 57 comparison sources (Section~\ref{sec:proper_motions}).

\startlongtable
\begin{deluxetable*}{lcccccc}
\tablewidth{0pt}
\tablecaption{NIRC2--NIRCam Proper Motions of STORM~58 and Surrounding Sources\label{tab:proper_motions}}
\tablehead{
\colhead{Name} & \colhead{$\alpha$} & \colhead{$\delta$} & \colhead{NIRC2 Method\tablenotemark{a}} & \colhead{NIRCam Method\tablenotemark{b}} & \colhead{$\mu_E$} & \colhead{$\mu_N$} \\
\colhead{} & \colhead{(J2022.7485)} & \colhead{(J2022.7485)} &  &  & \colhead{(mas yr$^{-1}$)} & \colhead{(mas yr$^{-1}$)}
}
\startdata
STORM~58 & 05:35:16.053 & $-$05:23:30.70 & G & G & $+1.84 \pm 0.37$ & $+2.17 \pm 0.26$ \\
\hline
STORM~54 & 05:35:17.064 & $-$05:23:08.87 & G & G & $+0.57 \pm 0.49$ & $+1.31 \pm 0.33$ \\
STORM~55 & 05:35:16.553 & $-$05:22:53.63 & G & G & $+4.26 \pm 0.50$ & $+1.18 \pm 0.36$ \\
STORM~60 & 05:35:16.408 & $-$05:23:11.31 & G & G & $+2.04 \pm 0.37$ & $+2.37 \pm 0.26$ \\
STORM~61 & 05:35:16.072 & $-$05:23:24.38 & M & G & $+2.81 \pm 0.43$ & $-2.35 \pm 0.34$ \\
STORM~62 & 05:35:16.165 & $-$05:23:10.99 & G & G & $+0.87 \pm 0.37$ & $-1.61 \pm 0.26$ \\
STORM~64 & 05:35:15.357 & $-$05:23:21.38 & G & G & $+1.39 \pm 0.38$ & $+0.02 \pm 0.26$ \\
STORM~66 & 05:35:15.178 & $-$05:23:04.91 & G & G & $-0.34 \pm 0.40$ & $+0.87 \pm 0.29$ \\
STORM~67 & 05:35:15.075 & $-$05:23:23.24 & G & G & $+2.86 \pm 0.39$ & $+0.05 \pm 0.27$ \\
STORM~68 & 05:35:14.997 & $-$05:23:14.24 & G & G & $+2.53 \pm 0.40$ & $+0.30 \pm 0.28$ \\
STORM~69 & 05:35:14.810 & $-$05:23:04.75 & M & G & $+0.87 \pm 0.47$ & $+0.26 \pm 0.38$ \\
STORM~70 & 05:35:14.147 & $-$05:23:01.05 & G & G & $+1.59 \pm 0.54$ & $-1.57 \pm 0.37$ \\
STORM~73 & 05:35:14.293 & $-$05:23:04.20 & G & G & $+0.57 \pm 0.54$ & $+1.42 \pm 0.36$ \\
STORM~233 & 05:35:15.560 & $-$05:23:18.20 & G & G & $+3.07 \pm 0.38$ & $+0.20 \pm 0.26$ \\
STORM~234 & 05:35:14.743 & $-$05:23:30.38 & G & G & $+1.82 \pm 0.41$ & $-1.60 \pm 0.28$ \\
STORM~373 & 05:35:17.068 & $-$05:23:34.02 & S & R & $+1.12 \pm 0.41$ & $+1.45 \pm 0.53$ \\
STORM~375 & 05:35:16.982 & $-$05:23:00.94 & S & R & $+3.20 \pm 0.46$ & $+1.84 \pm 0.56$ \\
STORM~377 & 05:35:16.903 & $-$05:22:55.03 & M & R & $+1.49 \pm 0.59$ & $+0.73 \pm 0.48$ \\
STORM~378 & 05:35:16.870 & $-$05:23:07.07 & M & R & $+2.54 \pm 0.58$ & $-0.01 \pm 0.46$ \\
STORM~379 & 05:35:16.771 & $-$05:23:28.11 & M & R & $+1.76 \pm 0.57$ & $-2.93 \pm 0.44$ \\
STORM~381 & 05:35:16.754 & $-$05:23:16.43 & M & R & $+2.98 \pm 0.57$ & $-0.24 \pm 0.44$ \\
STORM~382 & 05:35:16.662 & $-$05:23:28.90 & M & R & $+1.50 \pm 0.43$ & $-0.92 \pm 0.34$ \\
STORM~383 & 05:35:16.622 & $-$05:23:16.15 & M & R & $+2.25 \pm 0.43$ & $-3.49 \pm 0.37$ \\
STORM~384 & 05:35:16.493 & $-$05:22:56.47 & M & G & $+2.32 \pm 0.44$ & $-1.43 \pm 0.38$ \\
STORM~386 & 05:35:16.291 & $-$05:23:16.54 & M & R & $+2.11 \pm 0.43$ & $+1.57 \pm 0.34$ \\
STORM~387 & 05:35:16.233 & $-$05:23:19.11 & M & G & $+0.38 \pm 0.57$ & $-1.38 \pm 0.44$ \\
STORM~388 & 05:35:16.146 & $-$05:22:55.29 & M & R & $+1.16 \pm 0.45$ & $+0.64 \pm 0.39$ \\
STORM~389 & 05:35:16.081 & $-$05:23:27.80 & M & G & $+3.08 \pm 0.43$ & $+0.52 \pm 0.34$ \\
STORM~390 & 05:35:16.109 & $-$05:23:14.17 & M & G & $+2.82 \pm 0.43$ & $+0.90 \pm 0.35$ \\
STORM~393 & 05:35:15.812 & $-$05:23:11.91 & M & G & $+4.35 \pm 0.43$ & $+1.68 \pm 0.35$ \\
STORM~394 & 05:35:15.872 & $-$05:23:10.80 & M & G & $+1.69 \pm 0.43$ & $-0.40 \pm 0.35$ \\
STORM~396 & 05:35:15.881 & $-$05:23:01.96 & M & R & $+2.36 \pm 0.44$ & $-1.41 \pm 0.37$ \\
STORM~398 & 05:35:15.843 & $-$05:23:22.48 & S & R & $+5.12 \pm 0.31$ & $+0.45 \pm 0.40$ \\
STORM~399 & 05:35:15.850 & $-$05:23:25.58 & M & R & $+3.53 \pm 0.43$ & $-1.91 \pm 0.34$ \\
STORM~400 & 05:35:15.798 & $-$05:23:26.55 & M & R & $+4.49 \pm 0.43$ & $+2.41 \pm 0.34$ \\
STORM~403 & 05:35:15.637 & $-$05:22:56.42 & S & R & $+1.51 \pm 0.44$ & $+1.46 \pm 0.48$ \\
STORM~406 & 05:35:15.601 & $-$05:22:58.89 & M & G & $+1.75 \pm 0.59$ & $-0.26 \pm 0.47$ \\
STORM~409 & 05:35:15.381 & $-$05:23:33.37 & M & R & $+1.37 \pm 0.58$ & $+0.40 \pm 0.45$ \\
STORM~410 & 05:35:15.364 & $-$05:23:24.11 & M & G & $+3.36 \pm 0.44$ & $-0.79 \pm 0.35$ \\
STORM~411 & 05:35:15.264 & $-$05:22:56.87 & M & R & $+2.12 \pm 0.46$ & $+0.59 \pm 0.39$ \\
STORM~412 & 05:35:15.301 & $-$05:23:23.17 & M & R & $-0.14 \pm 0.44$ & $+0.44 \pm 0.35$ \\
STORM~414 & 05:35:15.211 & $-$05:23:18.78 & M & R & $+1.56 \pm 0.44$ & $+1.40 \pm 0.35$ \\
STORM~416 & 05:35:15.043 & $-$05:23:00.97 & M & G & $+1.53 \pm 0.46$ & $+0.41 \pm 0.38$ \\
STORM~418 & 05:35:14.934 & $-$05:23:28.99 & M & R & $+1.10 \pm 0.46$ & $+1.62 \pm 0.38$ \\
STORM~419 & 05:35:14.875 & $-$05:23:05.09 & M & R & $+1.13 \pm 0.46$ & $-1.81 \pm 0.38$ \\
STORM~420 & 05:35:14.836 & $-$05:23:16.01 & M & G & $+1.92 \pm 0.46$ & $-2.06 \pm 0.36$ \\
STORM~422 & 05:35:14.726 & $-$05:23:22.87 & M & R & $+1.53 \pm 0.46$ & $+0.91 \pm 0.36$ \\
STORM~423 & 05:35:14.668 & $-$05:23:01.84 & M & R & $+2.17 \pm 0.61$ & $-1.16 \pm 0.48$ \\
STORM~424 & 05:35:14.663 & $-$05:23:28.68 & M & G & $+1.53 \pm 0.60$ & $+0.43 \pm 0.46$ \\
STORM~426 & 05:35:14.535 & $-$05:23:03.60 & M & R & $+2.43 \pm 0.61$ & $+1.13 \pm 0.48$ \\
STORM~428 & 05:35:14.395 & $-$05:22:55.75 & M & R & $+3.31 \pm 0.62$ & $-0.34 \pm 0.50$ \\
STORM~429 & 05:35:14.368 & $-$05:22:54.07 & M & R & $+2.33 \pm 0.62$ & $+0.63 \pm 0.50$ \\
STORM~430 & 05:35:14.405 & $-$05:23:22.99 & M & R & $+1.98 \pm 0.61$ & $+3.53 \pm 0.46$ \\
STORM~431 & 05:35:14.316 & $-$05:23:08.31 & M & R & $+1.99 \pm 0.61$ & $-0.88 \pm 0.47$ \\
STORM~475 & 05:35:15.562 & $-$05:23:29.59 & M & G & $+2.24 \pm 0.44$ & $-1.52 \pm 0.35$ \\
STORM~476 & 05:35:15.542 & $-$05:23:15.71 & M & G & $+2.06 \pm 0.44$ & $-1.33 \pm 0.36$ \\
STORM~519 & 05:35:17.374 & $-$05:23:04.91 & M & R & $+3.28 \pm 0.58$ & $-0.07 \pm 0.47$ \\
STORM~521 & 05:35:16.849 & $-$05:23:26.29 & M & G & $+0.62 \pm 0.57$ & $-1.90 \pm 0.44$ \\
$\theta^1$ Ori A & 05:35:15.828 & $-$05:23:14.33 & S & S & $+1.83 \pm 0.33$ & $+0.35 \pm 0.41$ \\
$\theta^1$ Ori B & 05:35:16.136 & $-$05:23:06.76 & S & S & $+1.07 \pm 0.35$ & $+1.38 \pm 0.42$ \\
$\theta^1$ Ori C & 05:35:16.470 & $-$05:23:22.90 & S & S & $+1.48 \pm 0.30$ & $+1.10 \pm 0.39$ \\
$\theta^1$ Ori D & 05:35:17.260 & $-$05:23:16.56 & S & S & $+2.48 \pm 0.40$ & $-0.12 \pm 0.53$ \\
$\theta^1$ Ori E & 05:35:15.774 & $-$05:23:09.86 & S & S & $+1.21 \pm 0.35$ & $+0.82 \pm 0.42$ \\
\nodata & 05:35:16.332 & $-$05:23:25.31 & M & G & $+2.23 \pm 0.57$ & $+2.03 \pm 0.44$ \\
\nodata & 05:35:16.326 & $-$05:23:22.55 & M & R & $-0.78 \pm 0.57$ & $+2.85 \pm 0.44$ \\
\nodata & 05:35:16.834 & $-$05:23:25.97 & G & G & $-0.16 \pm 0.48$ & $-1.03 \pm 0.30$ \\
\nodata & 05:35:16.766 & $-$05:23:30.11 & G & G & $+1.67 \pm 0.37$ & $-0.41 \pm 0.26$
\enddata
\tablecomments{STORM designations for the overarching program will be posted to Zenodo upon publication and linked here. Nine sources do not yet have STORM designations: the five Trapezium stars, listed by their $\theta^1$~Ori names, and four additional sources, listed by position only.}
\tablenotetext{a}{NIRC2 astrometric method: elliptical Gaussian fit (G), elliptical Moffat fit with non-linear pixels masked (M), or diffraction-spike symmetry (S).}
\tablenotetext{b}{NIRCam astrometric method: elliptical Gaussian fit (G), rotational symmetry of the PSF wings (R), or diffraction-spike symmetry (S).}
\end{deluxetable*}

\section{Diffraction-spike Astrometry \label{app:spike}}

\subsection{NIRC2 Position Measurements}

For diffraction-spike sources, we determine each source's position from the sixfold diffraction pattern produced by the Keck II secondary-mirror support structure and gaps between the hexagonal primary-mirror segments \citep{nelsonDesignKeckObservatory_1985}. Similar diffraction-spike approaches have been used to measure the positions of saturated sources in ground-based high-contrast imaging \citep[e.g.,][]{lafreniereGeminiDeepPlanet_2007,qinProgenitorStarSn_2024}. Our approach relies on the symmetry between opposing spikes to localize each source to the subpixel level. In the absence of phase errors, the diffraction spikes of an on-axis point source are symmetric about its position and have equal flux. However, residual wavefront errors can break PSF symmetry \citep[e.g.,][]{perrinStructureHighStrehl_2003,madurowiczAsymmetriesAdaptiveOptics_2019}. We therefore require only that opposing spikes have symmetric profiles, not equal flux. Each source is first extracted in a 321-pixel-wide cutout and smoothed with a Gaussian kernel with a FWHM equal to the median FWHM of the unsaturated PSF fits ($2.26 \, \mathrm{px}$, or $90 \, \mathrm{mas}$). To suppress the large-scale stellar halo, sky background, and nebulosity, we subtract a median-filtered image computed with a 31-pixel-wide running box (\texttt{scipy.ndimage.median\_filter}) and mask other sources. The diffraction-spike angles are given by

\begin{equation}
\begin{split}
\theta_{\mathrm{spike},k}
    &= (\mathtt{PARANG} - \mathtt{ROTPOSN} + \mathtt{INSTANGL} + 60k)^\circ, \\
&\qquad k \in \{0,1,2,3,4,5\}.
\end{split}
\end{equation}

Here, \texttt{PARANG}, \texttt{INSTANGL}, and \texttt{ROTPOSN} are header keywords for the parallactic angle, NIRC2 instrumental position-angle zero point of $0.7^\circ$, and rotator position, respectively. The angle $\theta_{\mathrm{spike},k}$ is measured counter-clockwise from $+\hat{y}$ on the detector. Note that $\mathtt{ROTPOSN} = 0^\circ$ for these field-tracking-mode observations.

\begin{figure*}
\includegraphics[width=\textwidth]{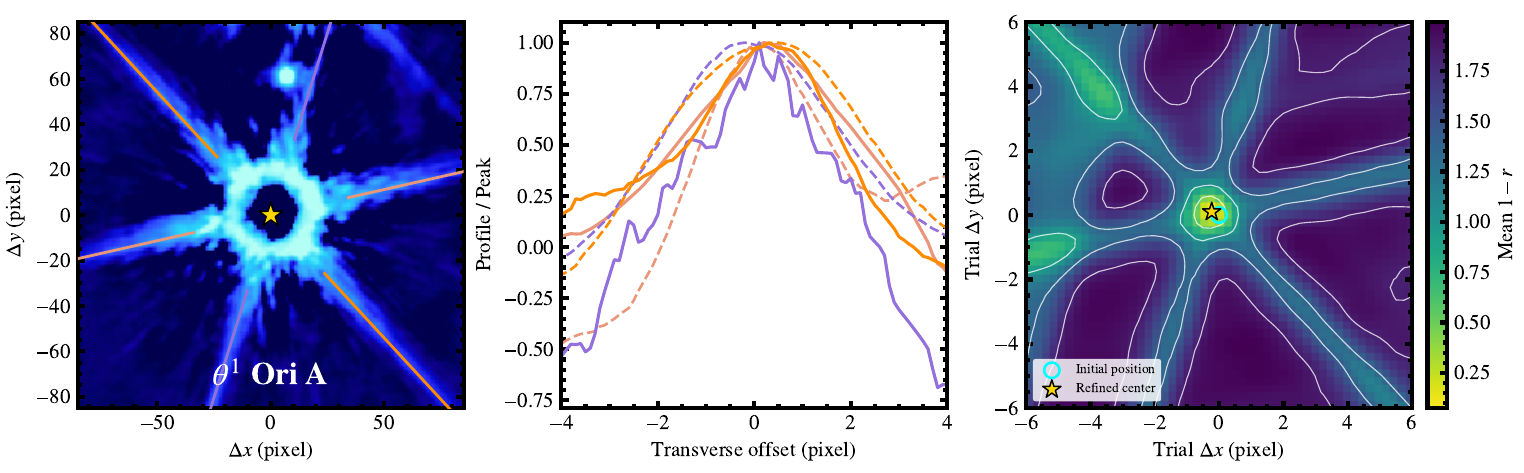}
\caption{Example NIRC2 diffraction-spike fit for $\theta^1$~Ori~A. The left panel shows the smoothed, median-subtracted data and the diffraction-spike arms; the star marks the fit position. The center panel shows the cross-spike profile of each arm normalized to its own peak, with colors matching the arms in the left panel and solid and dashed lines denoting opposing arms along a single axis. The right panel shows $1-r$ between opposing arms, averaged over the three axes, across trial offsets from the initial position (circle); the star marks the fit position. This procedure localizes diffraction-spike sources to the subpixel level.}
\label{fig:nirc2_spike}
\end{figure*}

For each trial center, we bilinearly interpolate the smoothed, median-subtracted image onto a grid along each diffraction spike's radial and transverse axes and take the median over radius to produce a cross-spike profile. Each profile is then median-subtracted and normalized. We quantify the symmetry of opposing spikes with Pearson's correlation coefficient $r$ across the central $\pm 2 \, \mathrm{px}$ of their transverse profiles. The position that minimizes $1-r$ is found on a grid of trial positions and then refined to subpixel precision with Powell minimization. Figure~\ref{fig:nirc2_spike} shows an example fit.

\subsection{NIRC2 Diffraction-spike Plate}

We fit a plate scale, a north-alignment angle, and per-frame translations ($c = 0$) to the 13 measurements of the eight diffraction-spike sources with Gaia DR3 proper motions, with their Gaia DR3 positions propagated to the NIRC2 epoch. This yields an effective plate scale of $39.713 \pm 0.007 \, \mathrm{mas \, px^{-1}}$, a north-alignment angle of $0.118 \pm 0.012^\circ$, and an rms residual of $7.1 \, \mathrm{mas}$, where the uncertainties are jackknife standard errors. We apply this plate only to the nine diffraction-spike sources, which we leave out of the membership comparison (Section~\ref{sec:proper_motions}). The north-alignment angle of the PSF-fit plate agrees with that of the diffraction-spike plate to within $0.8\sigma$, and its plate scale is smaller by $0.111 \pm 0.021\%$ (Section~\ref{sec:validation_spike}).

\subsection{Offset Between Diffraction-spike and PSF-fit Positions \label{sec:validation_spike}}

The PSF-fit positions do not lie on the diffraction-spike plate, which places the eight Gaia DR3 sources measured with PSF fits at east--north offsets of $(-47, -8)\,\mathrm{mas}$ and $(-14, -9)\,\mathrm{mas}$ from their Gaia DR3 positions in the first and second frames, respectively. A plate fit to these eight sources has a plate scale $0.112 \pm 0.027\%$ smaller than that of the diffraction-spike plate, consistent with the $0.111 \pm 0.021\%$ of the PSF-fit plate. To test whether this difference arises from the PSF structure, we estimate the positions of the five diffraction-spike sources without bright companions within ${\approx}1^{\prime\prime}$ ($\theta^1$~Ori~D and E and the three other Gaia DR3 diffraction-spike sources) from the centroid of the region enclosed by their $15{,}000 \, \mathrm{DN}$ isophotes. Relative to the diffraction-spike centers, the isophote centers lie on a frame expanded by $0.096 \pm 0.031\%$ across the field, consistent with the expansions inferred independently from the Gaia DR3 and HST sources. These three measurements, with different reference catalogs and estimators, therefore agree that the diffraction-spike pattern of each star in these frames is displaced from its core by an amount that varies linearly across the field and differs between the two exposures. Injection tests show that our fitting procedures do not produce such an offset. It is another case of light at large radii being displaced from the core (Section~\ref{sec:validation_psf}) and may arise from field-dependent, odd-symmetric aberrations \citep[e.g.,][]{hubyOnskyPerformanceQacits_2017}. We therefore do not combine the two types of measurement on one plate.

\subsection{NIRCam Position Measurements}

\begin{figure*}
\includegraphics[width=\textwidth]{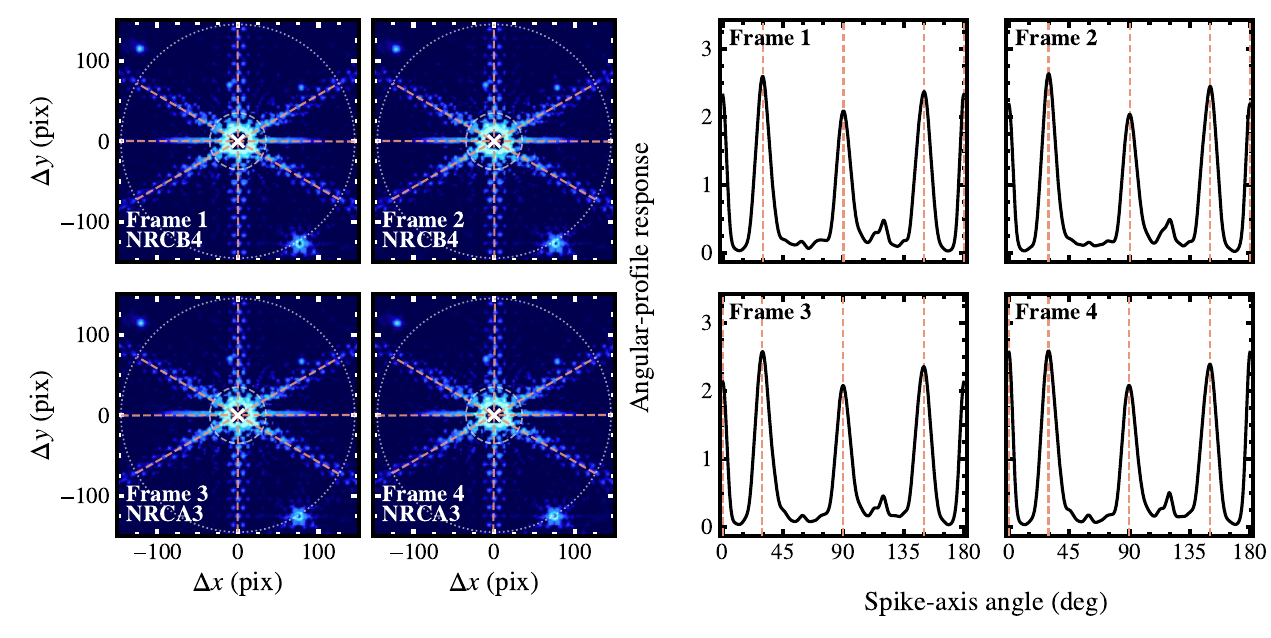}
\caption{NIRCam diffraction-spike astrometry of $\theta^1$~Ori~C. The left four panels show the processed cutout from each frame, centered on the fit position (white cross), with the adopted spike axes as dashed lines and the annulus used in the fit. The right four panels show the folded angular profile of each frame, with the adopted spike axes as dashed lines.}
\label{fig:thetaOriC}
\end{figure*}

The cores of the five Trapezium stars, $\theta^1$~Ori~A--E, are too heavily saturated for the Gaussian fits of Section~\ref{sec:nircam_astrometry}, so we measure their positions from the symmetry of their unsaturated diffraction spikes. Each star is extracted in a 321-pixel-wide cutout from each of the four \texttt{cal.fits} exposures. Nonfinite pixels are first replaced with the median of the cutout. As with the NIRC2 fits, each cutout is then smoothed with a Gaussian kernel (FWHM $= 2.35 \, \mathrm{px}$), and a 31-pixel-wide median-filtered image is subtracted to remove the slowly varying nebular background while preserving the diffraction spikes. The spike axes and center are measured within an annulus with inner radii of 25--$45 \, \mathrm{px}$ and outer radii of 90--$145 \, \mathrm{px}$, chosen for each star to isolate the clean, high-signal-to-noise portions of the spikes.

We identify the spike orientations from an angular profile of this annulus, folded at $180^\circ$ to combine the two opposing arms of each spike. The folded profile is then smoothed, and the four strongest axes separated by at least $15^\circ$ are adopted as the diffraction-spike axes. The spikes lie near $0^\circ$, $30^\circ$, $90^\circ$, and $150^\circ$ on the detector (see Figure~\ref{fig:thetaOriC}). When nearby sources or nebular structure cause this automated search to fail, we instead adopt the strongest local maximum within $8^\circ$ of each expected spike axis. The source center is the point about which the four diffraction spikes are most symmetric, found by comparing the intensities of opposing spike arms at each trial center. Trial centers lie within $\pm 3 \, \mathrm{px}$ of the predicted source position, and the best solution is then refined to subpixel precision with Nelder--Mead minimization.

\bibliographystyle{aasjournal}
\bibliography{references}

\end{document}